\pdfoutput=1
\PassOptionsToPackage{unicode}{hyperref}
\PassOptionsToPackage{hyphens}{url}
\documentclass[
  12pt,
]{article}
\usepackage{amsmath,amssymb}
\usepackage[T1]{fontenc}
\usepackage[utf8]{inputenc}
\usepackage{textcomp}
\usepackage[]{mathptmx}
\IfFileExists{upquote.sty}{\usepackage{upquote}}{}
\IfFileExists{microtype.sty}{
  \usepackage[]{microtype}
  \UseMicrotypeSet[protrusion]{basicmath} 
}{}
\makeatletter
\@ifundefined{KOMAClassName}{
  \IfFileExists{parskip.sty}{%
    \usepackage{parskip}
  }{
    \setlength{\parindent}{0pt}
    \setlength{\parskip}{6pt plus 2pt minus 1pt}}
}{
  \KOMAoptions{parskip=half}}
\makeatother
\usepackage{xcolor}
\usepackage[margin=1in]{geometry}
\usepackage{longtable,booktabs,array}
\usepackage{calc} 
\usepackage{etoolbox}
\makeatletter
\patchcmd\longtable{\par}{\if@noskipsec\mbox{}\fi\par}{}{}
\makeatother
\IfFileExists{footnotehyper.sty}{\usepackage{footnotehyper}}{\usepackage{footnote}}
\makesavenoteenv{longtable}
\usepackage{graphicx}
\graphicspath{{./}{figures/}}
\makeatletter
\def\maxwidth{\ifdim\Gin@nat@width>\linewidth\linewidth\else\Gin@nat@width\fi}
\def\maxheight{\ifdim\Gin@nat@height>\textheight\textheight\else\Gin@nat@height\fi}
\makeatother
\setkeys{Gin}{width=\maxwidth,height=\maxheight,keepaspectratio}
\makeatletter
\def\fps@figure{htbp}
\makeatother
\providecommand{\tightlist}{%
  \setlength{\itemsep}{0pt}\setlength{\parskip}{0pt}}
\usepackage{etoolbox}\AtBeginEnvironment{longtable}{\footnotesize}\usepackage{caption}
\makeatletter\@beginparpenalty=0\@endparpenalty=0\@itempenalty=0\makeatother\predisplaypenalty=0\usepackage{float}
\IfFileExists{bookmark.sty}{\usepackage{bookmark}}{\usepackage{hyperref}}
\IfFileExists{xurl.sty}{\usepackage{xurl}}{} 
\hypersetup{
  pdftitle={Friction Control for Risk-Based Authentication: The Price of the Guarantee in Poisoned Events},
  hidelinks,
  pdfcreator={LaTeX via pandoc}}

\title{Friction Control for Risk-Based Authentication: The Price of the
Guarantee in Poisoned Events}
\author{}
\date{}

\begin{document}
\maketitle

Zablon Ombiro

Strathmore University, Nairobi, Kenya

Corresponding author: zablon.ombiro@strathmore.edu

\hypertarget{abstract}{%
\subsection{Abstract}\label{abstract}}

Risk-based authentication challenges a login only when it looks risky.
Operators budget for the share of legitimate logins challenged
(friction), but a fixed threshold does not hold it when behaviour
drifts. Online conformal methods hold it for any score sequence; we ask
what that costs in security. On a 1.1\% sample of a public login data
set, adaptive conformal inference (ACI) held friction at 4.95--5.01\%
against a 5\% target, but random challenges gave 5.05\%, so friction on
target is no evidence of security. The guarantee has a price in poisoned
events: a rule that holds friction must raise its threshold after
challenged logins that prove legitimate, and an adversary with a few
accounts can supply them. The number of events needed is about
\(\alpha\) times the memory of the rule: 11 for ACI, 25 for a 500-score
rolling window and 90 to 468 for monthly recalibration at \(\alpha\) =
0.05. With 25 poisoned logins drawn from real account histories,
next-day detection of a geo-targeted attacker fell from 0.89 to 0.16 for
ACI, and ordinary logins from many accounts raised friction from 5.3\%
to 18\%. We describe bounded adaptive step-up (BAS), an anti-windup
version of ACI with a per-account cap and an audit identity; under the
same attack it kept detection at 0.74 at friction 4.29--4.57\%, but it
does not help against an adversary with many accounts. The attacks are
simulated; no real attack traffic was available. The guarantee is a
control loop needing anti-windup and audit, not a certificate.

\textbf{Keywords:} \emph{risk-based authentication; step-up
authentication; adaptive conformal inference; feedback poisoning;
threshold inflation; distribution shift; user friction; account
takeover}

\hypertarget{introduction}{%
\section{1 Introduction}\label{introduction}}

When a customer logs in to a banking app, the service must decide
whether to let them in or to ask for a second factor. Risk-based
authentication (RBA) automates the decision: it scores each login from
features such as IP address, browser and device, and challenges (``steps
up'') the logins whose score exceeds a threshold (Freeman et al.~2016;
Wiefling et al.~2019). The number an operator budgets for is the share
of legitimate logins that are challenged, which we call friction. It
drives support cost and abandonment: in an earlier prototype of
multi-factor authentication for mobile banking, a PIN with a one-time
code took about 13 seconds to complete and a one-time code with a phone
call about 25 seconds (Ombiro 2016). Friction is nevertheless set only
indirectly, through the threshold. Wiefling et al.~(2023) showed on a
large single-sign-on service that the rate of re-authentication depends
strongly on how many earlier logins a user has, and Khadka and Das
(2026) frame authentication in financial systems as a constrained,
sequential risk-cost optimisation problem. A recent systematic review of
41 studies of adaptive authentication on mobile devices finds
implementations fragmented and often short of user expectations
(Podapati et al.~2025). None of these works gives a way to hold friction
at a target once behaviour changes.

Statistics offers one. Split conformal prediction sets a threshold from
held-out legitimate scores so that a new legitimate score exceeds it
with a chosen probability, if calibration and deployment data are
exchangeable (Vovk et al.~2005; Bates et al.~2023). Exchangeability
fails under drift (Barber et al.~2023), and drift is the normal
condition in fraud (Dal Pozzolo et al.~2018). Adaptive conformal
inference (ACI) removes the assumption: after each outcome it moves the
working level up or down, and the long-run error rate stays near the
target for any sequence of scores (Gibbs and Candès 2021). Applied to
step-up, with feedback from legitimate logins only, ACI turns friction
into a quantity that can be set and held.

This paper asks what that guarantee costs in a security setting. The
answer is that \textbf{the friction guarantee has a price in poisoned
events}, and that the price can be written down and measured. We reach
four conclusions.

First, holding friction is easy and says nothing about security. A
rolling window of recent legitimate scores comes close to ACI, and a
rule that challenges logins at random meets the target with no detection
at all. The comparison that matters is detection at equal friction, and
there the adaptive rules are indistinguishable at a 5\% target.

Second, a rule that holds friction must raise its threshold after
challenged logins that prove legitimate, and the adversary can supply
such logins from his own accounts. We call this a threshold-inflation
attack. Proposition 2 and a cost law give the price: the number of
poisoned events is the slack of the guarantee divided by 1 \(-\)
\(\alpha\), about \(\alpha\) times the memory of the rule. The guarantee
has a second side. Ordinary logins that are not challenged push the
threshold the other way and raise friction for real users, the mirror
attack. Both are measured here, with poisoned logins whose features are
generated from real account histories (Section 6).

Third, the damage can be limited if the unconditional guarantee is given
up in a controlled way. BAS clips the state of ACI (anti-windup), lets
each account's feedback move the level a bounded number of times per
day, and replaces the unconditional bound by an exact identity whose
correction terms are recorded (Proposition 3). Its floor is the
detection of a fixed threshold at \(\alpha\)/4. It costs some friction
accuracy, and it does not stop an adversary who controls many accounts.

Fourth, the effect depends on traffic. The attack needs a number of
events that is a share \(\alpha\)/(1 \(-\) \(\alpha\)) = 5.3\% of the
legitimate traffic of the stratum over the memory of the rule. It is
severe for small or quiet populations and costly for busy ones (Section
7.8).

Contributions. (1) A comparison of friction-control rules at equal
friction, including baselines that earlier conformal work on fraud and
anomaly detection omits. (2) A cost law for threshold inflation, with an
exact counting result for ACI and for rolling windows, a measurement
against realistic poisoned logins, and the mirror attack. (3) BAS,
described as anti-windup clipping with an audit identity, and its
measured costs and limits. (4) An open evaluation on two public data
sets, with all seeds and 20 attack times. We do not claim a new
conformal theorem. The friction bound is that of Gibbs and Candès
(2021); that a threshold learned from the stream can be manipulated
through that stream is a known class of attack (Section 2). What is new
is this instance of it, the counting of poisoned events for ACI, windows
and recalibration, the windup mechanism in a conformal controller, and
the evidence for step-up authentication.

\hypertarget{background-and-related-work}{%
\section{2 Background and related
work}\label{background-and-related-work}}

\textbf{Risk-based authentication.} Freeman et al.~(2016) score a login
by comparing how likely its feature values are for the user with how
likely they are overall. Wiefling et al.~(2019) studied eight online
services to see which features deployed systems use, and Wiefling et
al.~(2023) evaluated the approach on 3.3 million users of a Norwegian
single-sign-on service, reporting how re-authentication rates depend on
login history, and released a synthesised data set. Their thresholds are
tuned to block a chosen share of modelled attackers; the paper measures
re-authentication rates and gives no guarantee on them under drift. NIST
SP 800-63B-4 (NIST 2025) classes out-of-band authentication over the
telephone network as a restricted authenticator, which raises the cost
of each challenge and the value of controlling how often one is issued.

\textbf{Conformal control of false alarms.} Split conformal prediction
and its group-wise (Mondrian) form give finite-sample validity under
exchangeability (Vovk et al.~2003, 2005). Bates et al.~(2023) obtain
conformal p-values for outlier detection, Angelopoulos et al.~(2024b)
extend the approach from error rates to other monotone losses, and
Bashari et al.~(2025) show that, under non-adversarial contamination of
the reference set, the resulting test is conservative. Closest to our
setting, Bista et al.~(2026) wrap a classifier in a conformal layer that
controls how often legitimate inputs trigger an intervention tier; their
guarantee assumes exchangeability and they leave shift to experiment.
Conformal methods have also been proposed for insurance fraud (Yang and
Hong 2025) and industrial fault detection (Mei et al.~2025), and a
recent open-source package covers conformal anomaly detection from split
calibration to more data-efficient and shift-aware variants (Hennhöfer
et al.~2026).

\textbf{Online conformal methods.} Gibbs and Candès (2021) introduced
ACI and proved the bound we restate as Proposition 1. Later work tunes
or aggregates the step size (Zaffran et al.~2022; Bhatnagar et al.~2023;
Gibbs and Candès 2024; Angelopoulos et al.~2024a) and adds integral and
scorecasting terms to control the error (Angelopoulos et al.~2023).
Group-conditional guarantees on adversarial sequences are given by
Bastani et al.~(2022) and, without step-size tuning, by Bharti et
al.~(2026), who claim robustness to adversarial and unknown shifts;
running one ACI chain per disjoint group, as we do, is the simplest
case. El Halabi and Brandt (2026) analyse ACI with a fixed feedback
delay by decomposing the recursion into interleaved chains. Ge et
al.~(2025) study online conformal prediction when the label is seen only
if it falls in the prediction set, and Martinez Gil et al.~(2026)
calibrate anomaly scores of time-series foundation models with
weighted-quantile conformal bounds whose weights are learned from past
predictions, aiming at stable false-alarm control (preprint).

\textbf{Limits of self-calibrating monitors.} Atarmla (2026) shows that
the false-alarm guarantee of an online threshold tracker is an
accounting identity that holds whatever is to be detected, and that a
monitor which tolerates a class of drifts is blind to faults that look
like those drifts. Our cost law is the adversarial counterpart for
authentication: the drift can be manufactured through the feedback
channel, at a cost we count in events.

\textbf{Adversarial learning.} That a detector which learns its
threshold from the stream can be poisoned through the stream is well
established. Rubinstein et al.~(2009) poisoned the traffic matrices used
to train a network anomaly detector and defended with robust statistics.
Kloft and Laskov (2012) analysed the security of online centroid anomaly
detection, whose radius is moved by points the attacker supplies, and
gave the number of points needed as a function of the window. Paladini
et al.~(2023) poisoned fraud detectors with transactions the system
treats as legitimate. Bridges et al.~(2017) relate alert thresholds to
alert volumes in ensembles of adaptive detectors. Two recent papers
touch conformal guarantees directly. Wang et al.~(2026) study online
conformal prediction when the feedback signals are corrupted, by noise
or tampering, and give filtering and compensation defences; their
corruption flips the observed error indicator, whereas in our setting
every event is a genuine, correctly recorded legitimate login whose
content the adversary chose, so no indicator is wrong and filtering on
the indicator cannot work. De Toni et al.~(2026) show that a small group
can manipulate a risk-controlling recommender by coordinated reports and
move the guarantee to the individual user; our per-account cap is a
cruder version of the same idea. The \emph{class} of attack is therefore
known. What we add is this instance: a count of the poisoned events
needed to defeat ACI, a rolling window and recalibration that follows
from the guarantee itself (the cost law), the windup mechanism of the
conformal state, the mirror attack, evidence from step-up authentication
with features drawn from real histories, and a bounded controller whose
limits we measure.

\textbf{Drift and delayed feedback in fraud.} Dal Pozzolo et al.~(2018)
describe, on a private stream of card transactions, changing behaviour,
labels that arrive late and feedback limited to the alerts that the
system raised. Alencar et al.~(2026) survey drift detection when labels
are delayed or only partly available. We use these observations as
motivation and test delayed and contaminated feedback in Section 7.1.

\hypertarget{setting-and-the-friction-guarantee}{%
\section{3 Setting and the friction
guarantee}\label{setting-and-the-friction-guarantee}}

\hypertarget{setting}{%
\subsection{3.1 Setting}\label{setting}}

A scorer assigns each login a risk score \(s\); a higher score means a
riskier login. Users are divided into \(K=5\) groups, which we call
strata, by their number of earlier legitimate logins: 1--2, 3--5, 6--14,
15--49, and 50 or more. For stratum \(k\) we keep \(m_k\) scores of
legitimate logins from a calibration period, sorted as
\(s_{(1)}\le \dots \le s_{(m_k)}\). For a level \(\beta\), the threshold
is the empirical quantile

\[Q_k(\beta)=s_{(\operatorname{ceil}\left( (m_k+1)(1-\beta)\right))},\]

taken as \(+\infty\) when the index exceeds \(m_k\) and as \(-\infty\)
when it is below 1. A login is challenged when \(s>Q_k(\alpha_k)\),
where \(\alpha_k\) is the working level of its stratum. Within one
stratum, let the legitimate logins in time order be \(t=1,\dots,T\), and
let \(\mathrm{err}_t=1\) if login \(t\) was challenged and
\(\mathrm{err}_t=0\) otherwise. Friction is the share of legitimate
logins that were challenged,

\[F=\frac{1}{T}\sum_{t=1}^{T}\mathrm{err}_t .\]

ACI adjusts the working level after each legitimate outcome:

\[\alpha_{t+1}=\alpha_t+\gamma\,(\alpha-\mathrm{err}_t),\qquad \alpha_1=\alpha, \qquad (1)\]

where \(\alpha\) is the friction target and \(\gamma>0\) is the step
size. In words: each challenged legitimate login lowers the level, which
raises the threshold, and each unchallenged one raises the level
slightly.

The outcome is observed as follows. A challenged user who passes the
second factor, and an unchallenged user about whom no complaint arrives,
are both recorded as legitimate. This is the feedback an operator has,
and it is the channel that the attack of Section 4 uses.

\hypertarget{the-guarantee}{%
\subsection{3.2 The guarantee}\label{the-guarantee}}

\textbf{Proposition 1 (Gibbs and Candès 2021, Proposition 4.1, stated
for step-up).} Run Eq. (1) in a stratum with \(m\ge 1/\alpha-1\)
calibration scores, on any sequence of scores. Then:

\begin{enumerate}
\def\labelenumi{(\alph{enumi})}
\item
  \emph{Identity.} \[F-\alpha=\frac{\alpha_1-\alpha_{T+1}}{\gamma T}.\]
\item
  \emph{Bound.} For all \(t\),
  \(\;\frac{1}{m+1}-\gamma(1-\alpha)\le\alpha_t\le 1+\gamma\alpha\), and
  therefore
  \[|F-\alpha|\le\frac{\max\{\alpha,1-\alpha\}+\gamma}{\gamma T}.\]
\item
  \emph{Several strata.} With \(K\) strata and \(T\) legitimate logins
  in total, overall friction satisfies
  \[|F-\alpha|\le\frac{K\,(\max\{\alpha,1-\alpha\}+\gamma)}{\gamma T}.\]
\item
  \emph{Late feedback.} If outcomes are applied late and at most
  \(\tau\) are pending at any time (a login is pending from the moment
  its decision is made until its outcome is applied),
  \[|F-\alpha|\le\frac{\max\{\alpha,1-\alpha\}+\gamma(\tau+1)}{\gamma T}+\frac{\tau}{T}.\]
\end{enumerate}

\emph{Proof.} Summing Eq. (1) over \(t\) gives
\(\alpha_{T+1}=\alpha_1+\gamma\,(T\alpha-\sum_t \mathrm{err}_t)\), which
is (a). For (b), if \(\alpha_t<1/(m+1)\) the threshold is \(+\infty\),
no login is challenged and the level rises; the level can therefore fall
below \(1/(m+1)\) by at most one step of size \(\gamma(1-\alpha)\). If
\(\alpha_t\ge 1\) the threshold is \(-\infty\), every login is
challenged and the level falls; so \(\alpha_t\le 1+\gamma\alpha\). With
\(\alpha_1=\alpha\), the numerator in (a) is at most
\(\max\{\alpha,1-\alpha\}+\gamma\) in absolute value. Part (c) weights
(b) by \(T_k/T\) and sums over strata. For (d), take a time \(t\) with
\(\alpha_t>1\) and let \(u<t\) be the last time with \(\alpha_u\le 1\).
Every decision after \(u\) was a challenge, so the only updates that
raised the level after \(u\) came from the at most \(\tau\) outcomes
pending at \(u\), each by \(\gamma\alpha\). Hence
\(\alpha_t\le 1+\gamma\alpha(\tau+1)\), and in the same way
\(\alpha_t\ge \frac{1}{m+1}-\gamma(1-\alpha)(\tau+1)\). Summing Eq. (1)
over the outcomes already applied bounds their error sum, and the at
most \(\tau\) outcomes not yet applied change the total by at most
\(\tau\).

Parts (a) and (b) are the result of Gibbs and Candès, with a range that
is slightly sharper because the calibration set is finite; (c) and (d)
are short consequences. Part (d) carries no factor \(\tau/\gamma\)
because \(\tau\) counts pending outcomes in a single chain, whereas El
Halabi and Brandt (2026) treat a fixed forecast-horizon delay. With
\(\alpha=0.05\) and \(\gamma=0.005\) the bound in (b) equals \(191/T\)
(\(190.05/T\) with the sharper numerator \(1-\alpha+\gamma\alpha\)):
about 0.8 percentage points for a stratum of 24,000 logins, and of no
use for a stratum of a few hundred.

\hypertarget{what-the-guarantee-does-not-say}{%
\subsection{3.3 What the guarantee does not
say}\label{what-the-guarantee-does-not-say}}

Three properties of Proposition 1 matter for security and are easy to
overlook.

\emph{It does not involve the scorer.} Identity (a) holds for any
scores, including random ones. A rule that ignores the login and
challenges with probability \(\alpha\) also has friction \(\alpha\).
Friction on target is therefore a property of the controller, and all
evidence of security has to come from detection at that friction.

\emph{It is bought with a threshold that moves on demand.} The range in
(b) is reached through thresholds at the extremes: when legitimate users
have been challenged too often, the level falls until the threshold is
\(+\infty\) and nobody is challenged, whatever the score; when they have
been challenged too rarely, the level rises until everybody is. A
deployed system that limits the level to a narrower range gives up part
of (b). Section 4 shows what the unrestricted range costs.

\emph{It is an average over logins.} Section 7.5 shows how unevenly
friction falls on individual users.

\hypertarget{the-price-of-the-guarantee-threshold-inflation}{%
\section{4 The price of the guarantee: threshold
inflation}\label{the-price-of-the-guarantee-threshold-inflation}}

\hypertarget{threat-model}{%
\subsection{4.1 Threat model}\label{threat-model}}

The adversary wants a later attack login, whose score he can estimate,
to pass unchallenged. He controls a small number of accounts on the
service, obtained by registration or as mule accounts, and he can
complete the second factor on them. He can choose the context of his own
logins (a new device, a proxy, an unusual hour) and so give them high
scores. He cannot read the state of the controller or alter the feedback
of other users, and he needs no knowledge of the scorer beyond what
makes a login look unusual. For every login he makes he learns whether
it was challenged, and that is all he needs: the challenge outcome is
his oracle for the state of the controller. Each poisoned login is also
a legitimate login by its account and raises the account's history
count, so an account stays in a stratum for only a limited number of
poisoned logins: two in the stratum of 1--2 earlier logins, three, nine
and 35 in the next three, and without limit above 50. At least 13, 9, 3,
1 and 1 accounts are therefore needed for 25 poisoned logins in the five
strata, and 50, 34, 12, 3 and 1 for 100, in addition to the logins that
bring an account into the stratum.

The \emph{inflation attack} has two steps. (1) \emph{Inflate.} From his
own accounts, in the stratum of his target, he makes \(J\) logins that
score above the current threshold. Each is challenged, passes, and is
recorded as a legitimate login that was challenged; by Eq. (1) each
lowers the level by \(\gamma(1-\alpha)\). (2) \emph{Exploit.} While the
level is depressed, logins that would have been challenged pass. His own
attack is among them, and so are those of every other attacker. The
\emph{mirror attack} works in the other direction: ordinary logins from
his accounts, which are not challenged, each raise the level by
\(\gamma\alpha\) and so raise the friction that real users in the
stratum experience.

\hypertarget{the-cost-of-inflation}{%
\subsection{4.2 The cost of inflation}\label{the-cost-of-inflation}}

The guarantee of Proposition 1 is a bound on the cumulative deviation
\(D_T=\sum_{t\le T}\mathrm{err}_t-\alpha T\). A bound of this kind
limits how many logins in a row a rule can challenge, and that is the
number the adversary pays.

\textbf{Proposition 2 (cost of inflation; deterministic, per stratum).}
Consider any step-up rule that decides each login from the earlier
feedback of its stratum and satisfies \(D_T\le B(T)\) for all \(T\) and
all score sequences, where \(B(T)\le B\). If the deviation is \(D\) when
a run of logins begins, then at most
\(\operatorname{floor}\left( (B-D)/(1-\alpha)\right)\) consecutive
logins of the run are challenged. In particular, from any state, among
any \(\operatorname{floor}\left( 2B/(1-\alpha)\right)+1\) consecutive
logins of one stratum at least one is not challenged, whatever their
scores.

\emph{Proof.} Each challenged login adds \(1-\alpha\) to the deviation.
After \(n\) consecutive challenges the deviation is \(D+n(1-\alpha)\),
which must not exceed \(B\), so \(n\le (B-D)/(1-\alpha)\). Since
\(D\ge -B\) whenever the lower bound also holds, \(n\le 2B/(1-\alpha)\).

The proposition says that, against a rule with a worst-case guarantee, a
run of challenged poisoned logins of bounded length ends with a login
that is not challenged, and that for a threshold rule a login scoring no
more than that poisoned login would then also have passed. It does not
say that every rule is equally cheap to attack. It gives a \emph{cost
law}: the number of poisoned events is the one-sided slack of the
guarantee divided by \(1-\alpha\), and the slack is about \(\alpha\)
times the memory of the rule.

\textbf{Cost law.} For Mondrian+ACI the one-sided slack is
\(\alpha/\gamma\): by identity (a),
\(D_T=(\alpha_1-\alpha_{T+1})/\gamma\), and the threshold is \(+\infty\)
when the level has fallen to \(1/(m+1)\). From \(D=0\) the number of
challenged poisoned logins needed is exactly
\[n^{*}=\operatorname{ceil}\left(\frac{\alpha-1/(m+1)}{\gamma(1-\alpha)}\right)\approx\operatorname{ceil}\left(\frac{\alpha}{\gamma(1-\alpha)}\right) ,\]
which is 11 for \(\alpha=0.05\) and \(\gamma=0.005\) (the memory of the
rule is \(1/\gamma=200\) feedbacks). For a rolling window of \(W\)
scores the threshold becomes \(+\infty\) after exactly
\(W-\operatorname{ceil}\left( (W+1)(1-\alpha)\right)+1=\operatorname{floor}\left(\alpha(W+1)\right)\)
poisoned scores, which is 25 for \(W=500\). For recalibration every 30
days from a window of \(n_w\) scores, the quantile of the poisoned
window is \(+\infty\) after
\(\operatorname{floor}\left(\alpha(n_w+1)/(1-\alpha)\right)+1\) poisoned
scores, between 90 and 468 in our strata, depending on the traffic of
the stratum (Table 5). The same count in each case is \(\alpha\) times
the number of scores the rule remembers, up to the factor
\(1/(1-\alpha)\). For any rule that satisfies the guarantee with slack
\(U\), the quantile of the empirical distribution has breakdown point
\(\alpha\): a share \(\alpha\) of the scores that define the threshold
can move it anywhere. The numbers were checked by simulation against the
formulas (Section 7.4).

After the inflation, an unchallenged login raises the level by only
\(\gamma\alpha\), so each poisoned login is undone by
\((1-\alpha)/\alpha=19\) ordinary ones: the damage lasts about
\(19\,n^{*}\) legitimate logins at least.

\hypertarget{the-mirror-attack}{%
\subsection{4.3 The mirror attack}\label{the-mirror-attack}}

The same accounting works in the other direction. By identity (a),
\(D_T\ge-(1-\alpha_{\max})/\gamma\), where \(\alpha_{\max}\) is the
largest level the rule reaches, and each unchallenged login lowers the
deviation by \(\alpha\). About \((1-\alpha)/(\gamma\alpha)\) ordinary
logins therefore separate a rule at rest from the level at which every
login is challenged, which is 3,800 for \(\alpha=0.05\) and
\(\gamma=0.005\). They are cheap: they need no second factor and no
unusual context. They need not reach that limit to hurt. In the setting
of Section 7.5, 600 ordinary logins in one day raise the next-day
friction of the stratum from 5.3\% to 18\% under Mondrian+ACI and to
63\% under a rolling window, and 2,000 raise it to 44\% and 63\%. The
adversary gains no access this way; he raises the cost of the service
for every user of the stratum, which can push an operator to relax the
threshold. What matters for a defence is the number of ordinary events
that the controller treats as feedback from different users, and that is
what Section 5 limits.

\hypertarget{why-a-common-implementation-makes-inflation-worse}{%
\subsection{4.4 Why a common implementation makes inflation
worse}\label{why-a-common-implementation-makes-inflation-worse}}

Implementations usually restrict the level used in the quantile to
\([1/(m+1),\,0.5]\) but leave the state \(\alpha_t\) of Eq. (1)
unrestricted, so that identity (a) still holds. Under attack this is the
worst choice. Once the threshold sits at the largest calibration score,
poisoned logins that exceed it are still challenged, and each one pushes
the state further below zero. The state has no lower limit, so \(J\)
poisoned logins keep the threshold at its maximum for about
\(19\,(J-n^{*})\) legitimate logins. Control engineers call this effect
integrator windup: a controller keeps accumulating an error that it can
no longer act on. In Section 7.3, 100 poisoned logins hold the next-day
detection of Mondrian+ACI in the attacked stratum at 0.08 (against 0.89
without attack) and leave the seven-day average at 0.13.

\hypertarget{bounded-adaptive-step-up}{%
\section{5 Bounded adaptive step-up}\label{bounded-adaptive-step-up}}

Bounded adaptive step-up (BAS) is an anti-windup version of ACI with a
limit on what one account can contribute and an audit identity. None of
its parts is new in control engineering, and clipping an integrator
state is the standard remedy for windup; the conformal PID controller of
Angelopoulos et al.~(2023) likewise passes its integral term through a
saturation function. What is new here is the use of the clip as a stated
security property and the accounting that goes with it. BAS has four
elements.

\begin{enumerate}
\def\labelenumi{\arabic{enumi}.}
\tightlist
\item
  \textbf{Bounded state.} The update of Eq. (1) is replaced by
  \[\alpha_{t+1}=\min\{\alpha_{\mathrm{hi}},\ \max\{\alpha_{\mathrm{lo}},\ \alpha_t+\gamma\,(\alpha-\mathrm{err}_t)\}\}. \qquad (2)\]
  We use \(\alpha_{\mathrm{lo}}=\alpha/4\) and
  \(\alpha_{\mathrm{hi}}=4\alpha\), and require
  \(m_k\ge 1/\alpha_{\mathrm{lo}}-1\).
\item
  \textbf{Step size proportional to the target.} \(\gamma=\alpha/10\),
  so that one error moves the level by about a tenth of the target at
  any \(\alpha\).
\item
  \textbf{Per-account cap on all feedback.} The feedback of one account,
  challenged or not, moves the level at most twice per calendar day.
  This is the version that also limits the mirror attack, which uses
  unchallenged logins.
\item
  \textbf{Audit ledger.} The controller records \(C\), the sum of the
  corrections made by the bounds in Eq. (2); \(S_1\), the number of
  challenged legitimate logins that the cap left out; and \(S_0\), the
  number of unchallenged ones that it left out.
\end{enumerate}

\textbf{Proposition 3.} Under BAS, in a stratum with \(T\) legitimate
logins:

\begin{enumerate}
\def\labelenumi{(\alph{enumi})}
\item
  \emph{Detection floor.} For any feedback, the threshold never exceeds
  \(Q(\alpha_{\mathrm{lo}})\). Every login that scores above the
  \((1-\alpha_{\mathrm{lo}})\) quantile of the calibration scores is
  challenged. This is the detection of a fixed threshold at level
  \(\alpha/4\).
\item
  \emph{Recovery.} Each unchallenged feedback raises the level by
  \(\gamma\alpha\), so a level at the floor returns to \(\alpha\) after
  \(\operatorname{ceil}\left((\alpha-\alpha_{\mathrm{lo}})/(\gamma\alpha)\right)\)
  net unchallenged feedbacks; this is 150 for the settings above at
  \(\alpha=0.05\). The floor is reached after
  \(\operatorname{ceil}\left((\alpha-\alpha_{\mathrm{lo}})/(\gamma(1-\alpha))\right)=8\)
  challenged feedbacks.
\item
  \emph{Audit identity.}
  \[F-\alpha=\frac{\alpha_1-\alpha_{T+1}}{\gamma T}+\frac{C}{\gamma T}+\frac{S_1(1-\alpha)-S_0\,\alpha}{T}, \qquad (3)\]
  where the first term is at most
  \((\alpha_{\mathrm{hi}}-\alpha_{\mathrm{lo}})/(\gamma T)\) in absolute
  value, and \(C\), \(S_1\) and \(S_0\) are observed.
\end{enumerate}

\emph{Proof.} (a) The level is at least \(\alpha_{\mathrm{lo}}\), and
\(Q\) does not increase with the level. (b) Follows from Eq. (2). (c)
Write Eq. (2) as
\(\alpha_{t+1}=\alpha_t+\gamma(\alpha-\mathrm{err}_t)+c_t\), where
\(c_t\) is the correction made by the bounds, and sum over the feedbacks
that were applied, \(T_a=T-S_1-S_0\) of them. The \(S_1\) logins left
out by the cap each have \(\mathrm{err}=1\) and the \(S_0\) left out
have \(\mathrm{err}=0\); adding them back gives (3).

Identity (3) was checked numerically on 300 runs with the cap on
challenged feedback, on all feedback and off, with poisoned feedback
present; the largest residual was \(4\times10^{-16}\) (Section 7.4).

BAS gives up the unconditional bound of Proposition 1, as Proposition 2
says any rule that keeps the bound must pay for. In exchange, the
adversary can lower detection only to the floor in (a), and the operator
can see the attempt in the ledger. The cap changes the unit of the
adversary's cost from logins to accounts, and it has two costs of its
own: feedback left out by the cap is missing from the controller, so
friction moves away from target by the \(S_1\) and \(S_0\) terms of (3),
and an adversary with many accounts is not limited by it. Section 7
measures both.

\hypertarget{experimental-setup}{%
\section{6 Experimental setup}\label{experimental-setup}}

\textbf{Data.} We use the public Login Data Set for RBA (Wiefling et
al.~2022, 2023), synthesised by its authors from the logins of a
Norwegian single-sign-on service between February 2020 and February
2021. The file has 31,269,264 logins. Categorical feature frequencies
follow the real data; IP addresses and user-agent strings are generated,
round-trip times are reassigned and timestamps carry noise. The results
are therefore a methodological benchmark and not a measurement of any
bank. We take every fiftieth user by identifier plus every user with a
login flagged as account takeover: 86,396 users and 345,299 logins, that
is 1.1\% of the file. Because the sample holds one login in 91, the
traffic of a stratum in our data is about 91 times smaller than what the
service saw, and the poison counts and durations below should be read
with that in mind (Section 7.8). The public file flags 141 logins as
account takeover (the paper reports 87 in the original data); 29 fall in
our test period among logins that can be scored.

\textbf{Protocol.} The split is chronological: training February--June
2020 (60,744 legitimate logins), calibration July--August (28,919), test
September 2020--February 2021 (86,406 legitimate logins, 29 flagged
takeovers and 21,459 logins of each simulated attacker). A legitimate
login is a successful login that is neither from a listed attacker IP
nor flagged as takeover. Only logins with at least one earlier
legitimate login by the same user are scored, and all history features
use earlier legitimate logins only. Evaluation follows the order of
events: each login is decided first, and only then is the controller
updated, if the login was legitimate. The users' histories begin at the
start of the file, so histories are left-censored: a user with one
logged login may have had many earlier. All reported numbers come from
one end-to-end run (Section 9 and the repository describe the
environment).

\textbf{Features.} For each of seven categorical features we compute
whether the user has shown the value before, its frequency in the user's
history and the logarithm of its global frequency, together with history
size, time since last login, hour of day, round-trip time and the
Freeman score (27 features). Global frequency is estimated as
(g+1)/(N+V+1), with g the count of the value, N the number of legitimate
logins so far and V the number of distinct values seen. Counting from an
empty history is itself a source of drift in these features; Section 7.1
measures how much.

\textbf{Scorers.} (1) Freeman: the score of Freeman et al.~(2016) with
our smoothing. (2) IsolationForest (Liu et al.~2008) on legitimate
training logins. (3) LightGBM (Ke et al.~2017), (4) a multilayer
perceptron and (5) HistoryFormer, a two-layer Transformer encoder
(Vaswani et al.~2017) over the user's last 15 logins; these three are
trained to separate legitimate logins from simulated attackers S1 and
S2, with three seeds.

\textbf{Simulated attackers.} For a sample of legitimate logins we
generate: S1, an attacker IP with a random user agent; S2, a new IP in
the victim's usual country; S3, as S2 with the victim's usual browser,
operating system and device; S4, a replay of one of the victim's earlier
logins, which no login feature can separate from the user. Simulated
logins inherit the round-trip-time field of the login they are attached
to. S3 and S4 are not used in training. Section 7.7 compares S1 and S2
with the real logins from listed attacker IP addresses.

\textbf{Rules compared.} Static: the training-period quantile. Split
conformal: one calibration quantile. Mondrian conformal: one per
stratum. Monthly recalibration: per-stratum quantiles of the previous 61
days, refreshed every 30 days. Rolling window: the quantile of the last
500 legitimate scores per stratum. Global ACI: one chain for all users,
\(\gamma\) = 0.005. Mondrian+ACI: one chain per stratum, \(\gamma\) =
0.005, level clipped to {[}1/(m+1), 0.5{]}, state unclipped. BAS:
Section 5, with the cap on all feedback unless stated. Random: challenge
with probability \(\alpha\), using seed 0.

\textbf{Poisoned logins.} Three classes of poison are used.
\emph{Realistic} poison is generated by the same feature code as all
other logins, from accounts that have real histories in the data: P1 is
a login from a new IP, country, ASN, browser and device for an account
of the stratum, P2 is a login from a new IP in the account's usual
country with a new device, and P0 is an ordinary login of the account
(used for the mirror attack). Each poisoned login is scored by each
trained scorer, so its score is whatever the scorer gives it; the rows
come from outside the evaluation window, and they are recorded as
legitimate. \emph{Fixed-score} poison has the median score of simulated
attackers S1 or S2. \emph{Upper bound} poison has score +\(\infty\): it
is challenged by every threshold and is the worst case for the defender.
We report realistic poison as the headline and +\(\infty\) as a stated
upper bound. J poisoned events are applied at one time to one stratum;
under BAS with the per-account cap they come from J distinct accounts
unless stated.

\textbf{Attack measurement.} At a chosen time we apply the poison and
then measure the share of S1 and S2 logins in that stratum that are
challenged over the next day and over the next seven days, and the
friction of legitimate logins. Results are averaged over 20 attack
times, one per week of the test period, over all five strata and every
seed of the three learned scorers. A \emph{sustained} attack makes k
fresh accounts' poisoned logins every day for a week.

\hypertarget{results}{%
\section{7 Results}\label{results}}

\hypertarget{holding-friction-is-easy}{%
\subsection{7.1 Holding friction is
easy}\label{holding-friction-is-easy}}

\textbf{Table 1. Friction (\%) in the test period at a 5\% target, and
the largest stratum error (percentage points) over the five scorers.}
Mean of three seeds for learned scorers (Freeman and IsolationForest are
deterministic).

\begin{longtable}[]{@{}
  >{\raggedright\arraybackslash}p{(\columnwidth - 12\tabcolsep) * \real{0.2667}}
  >{\raggedleft\arraybackslash}p{(\columnwidth - 12\tabcolsep) * \real{0.1111}}
  >{\raggedleft\arraybackslash}p{(\columnwidth - 12\tabcolsep) * \real{0.1444}}
  >{\raggedleft\arraybackslash}p{(\columnwidth - 12\tabcolsep) * \real{0.1111}}
  >{\raggedleft\arraybackslash}p{(\columnwidth - 12\tabcolsep) * \real{0.0889}}
  >{\raggedleft\arraybackslash}p{(\columnwidth - 12\tabcolsep) * \real{0.1444}}
  >{\raggedleft\arraybackslash}p{(\columnwidth - 12\tabcolsep) * \real{0.1333}}@{}}
\toprule\noalign{}
\begin{minipage}[b]{\linewidth}\raggedright
Rule
\end{minipage} & \begin{minipage}[b]{\linewidth}\raggedleft
Freeman
\end{minipage} & \begin{minipage}[b]{\linewidth}\raggedleft
IsolationForest
\end{minipage} & \begin{minipage}[b]{\linewidth}\raggedleft
LightGBM
\end{minipage} & \begin{minipage}[b]{\linewidth}\raggedleft
MLP
\end{minipage} & \begin{minipage}[b]{\linewidth}\raggedleft
HistoryFormer
\end{minipage} & \begin{minipage}[b]{\linewidth}\raggedleft
Largest stratum error
\end{minipage} \\
\midrule\noalign{}
\endhead
\bottomrule\noalign{}
\endlastfoot
Static & 13.18 & 6.97 & 3.14 & 2.39 & 9.01 & 13.55 \\
Split conformal & 6.99 & 5.25 & 4.23 & 3.52 & 7.03 & 7.71 \\
Mondrian conformal & 6.32 & 5.41 & 4.56 & 3.68 & 7.19 & 2.93 \\
Monthly recalibration & 5.29 & 5.12 & 4.80 & 4.46 & 5.49 & 0.79 \\
Rolling window (500) & 5.04 & 4.93 & 4.97 & 4.97 & 5.01 & 0.20 \\
Global ACI & 5.00 & 5.00 & 5.00 & 4.99 & 5.00 & 4.80 \\
Mondrian+ACI & 5.01 & 4.99 & 4.97 & 4.95 & 5.01 & 0.20 \\
BAS (proposed) & 4.29 & 4.57 & 4.43 & 4.32 & 4.48 & 1.03 \\
Random & 5.05 & 5.05 & 5.05 & 5.05 & 5.05 & 0.22 \\
\end{longtable}

Table 1 and Figs. 1 and 2 give the comparison. Static and
once-calibrated thresholds miss the target in both directions:
2.39--13.18\% for static thresholds and 3.52--7.03\% for split
conformal, with stratum errors up to 7.71 points. Mondrian calibration
reduces the spread between strata but not the drift. Monthly
recalibration, the usual operational practice, gives 4.46--5.49\%. The
three online rules hold the target to varying degrees: the rolling
window at 4.93--5.04\% and Mondrian+ACI at 4.95--5.01\%. BAS gives
4.29--4.57\%, below target: the cap leaves out feedback, and Section 7.6
attributes the shortfall to the term S\(_0\alpha\)/T of the audit
identity. Global ACI holds the overall rate but leaves stratum errors of
up to 4.80 points, which is the case for separate chains. The random
rule gives 5.05\%. At a 1\% target the ordering is the same (static
0.70--4.54\%, split 0.83--1.82\%, rolling 0.98--1.02\%, Mondrian+ACI
0.99--1.00\%, BAS 0.88--1.06\%).

\textbf{Cold start.} Counting from an empty history raises the apparent
drift, so we repeated the calibration comparison with the first 28 and
56 days of the file used only to warm up the global counters and removed
from training (Freeman, IsolationForest and LightGBM seed 0 only).
Split-conformal friction moved from 5.25\% to 4.78\% for IsolationForest
and from 4.25\% to 3.98\% for LightGBM, and did not move for Freeman
(6.99\%); static-threshold friction for Freeman fell from 13.2\% to
11.6\%. The miss of once-calibrated thresholds is therefore only in
small part a cold-start artefact; most of it remains with 56 days of
warm-up. The remaining drift is partly real (the calendar, the mix of
users) and partly an effect of left-censored histories, which we cannot
separate in this file.

\begin{figure}
\centering
\includegraphics[width=6.3in,height=\textheight]{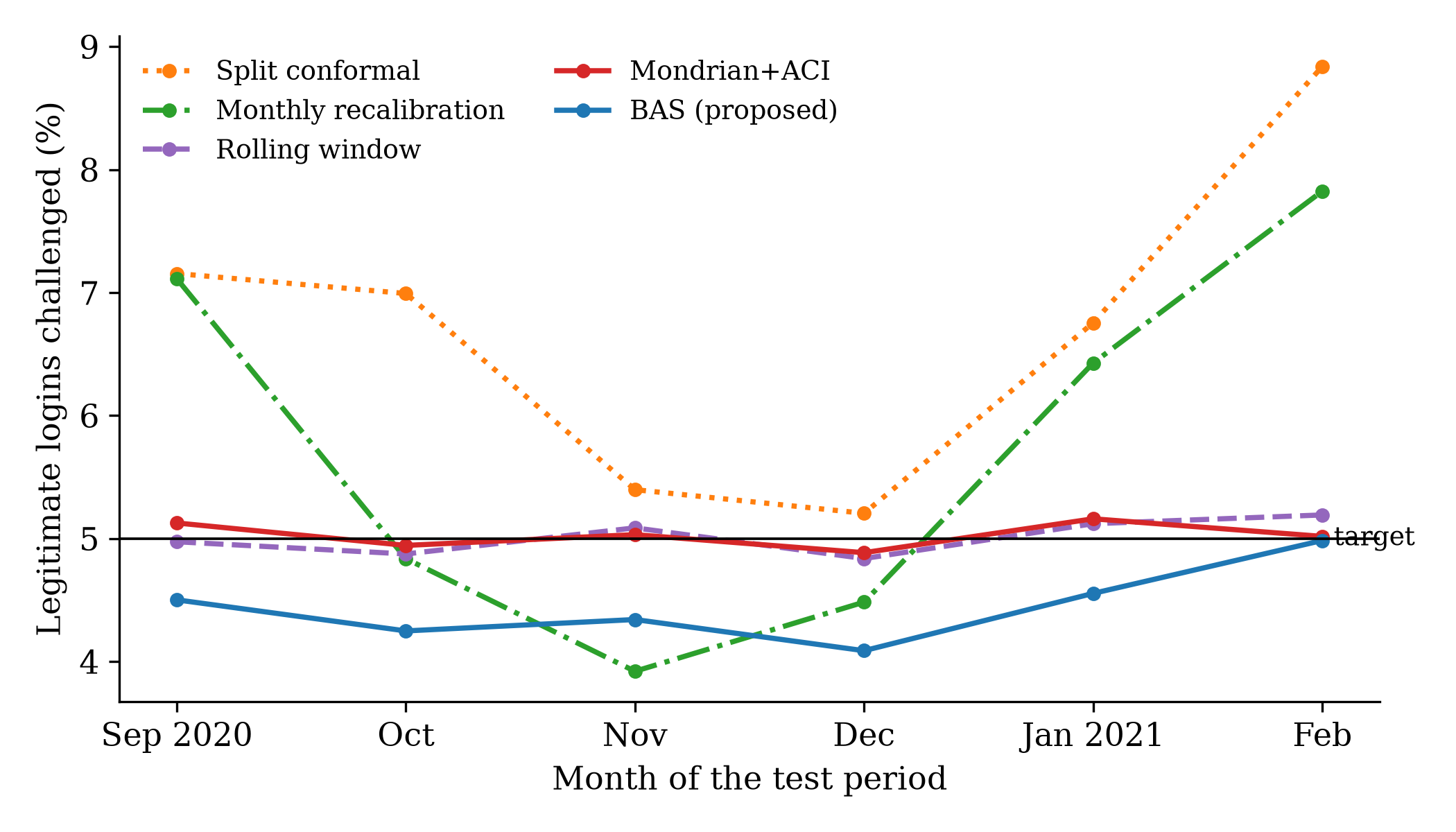}
\caption{\textbf{Figure 1. Share of legitimate logins challenged in each
month of the test period, HistoryFormer scorer, 5\% target.} Rules as in
Table 1; seed 0.}
\end{figure}

\begin{figure}
\centering
\includegraphics[width=6.3in,height=\textheight]{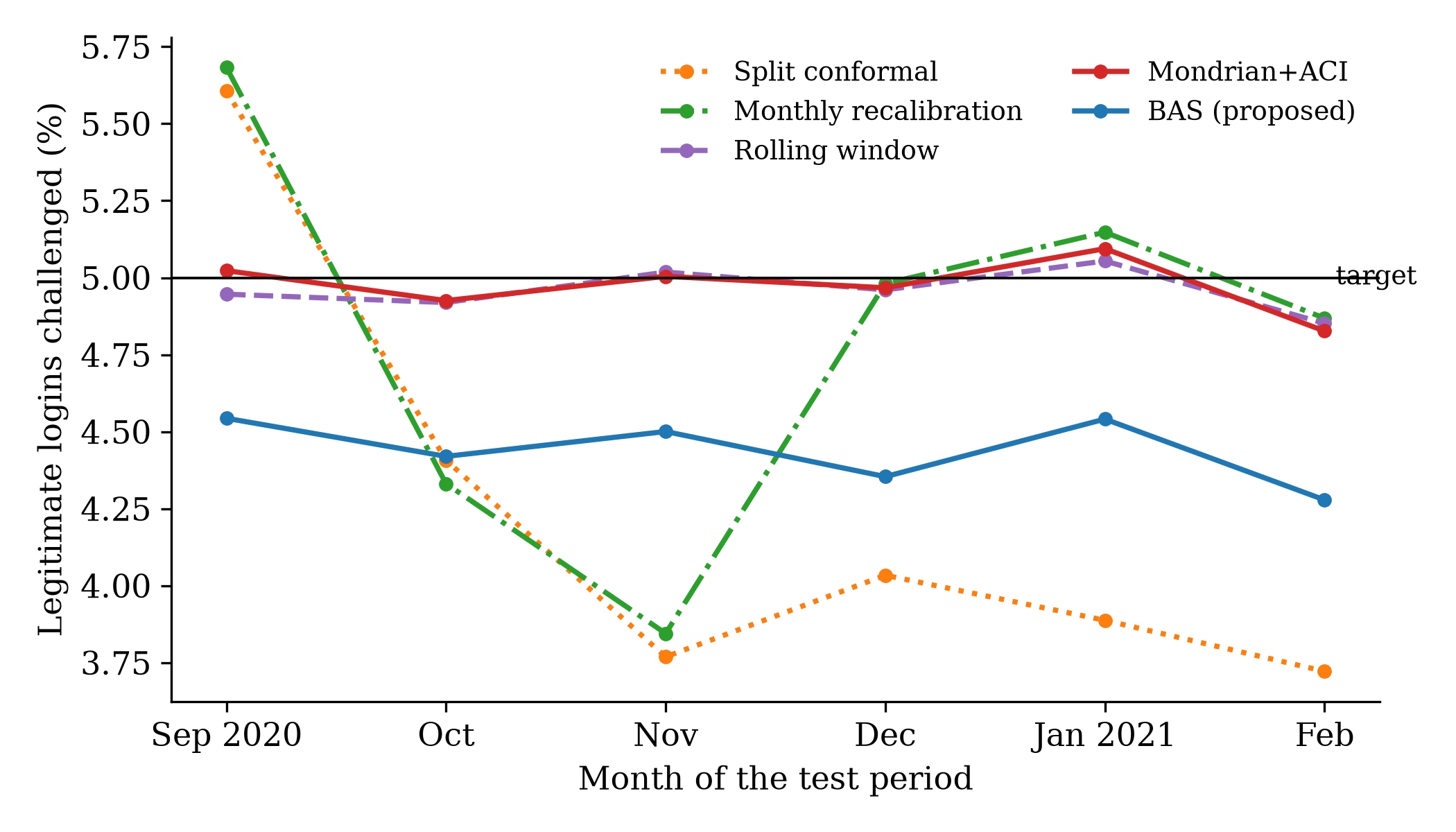}
\caption{\textbf{Figure 2. Share of legitimate logins challenged in each
month of the test period, LightGBM scorer, 5\% target.} Rules as in
Table 1; seed 0.}
\end{figure}

Identity (a) of Proposition 1 held to machine precision in every run.
Under delayed feedback, friction moved by at most 0.06 points for delays
of up to 1,000 pending outcomes, 0.06 for one day and 0.22 for seven
days; with 30 days of unrevealed outcomes it moved by 8.15 points, as
the \(\tau\)/T term of part (d) permits. Feeding undetected S3 attackers
back as legitimate, at 3.6--4.9\% of legitimate volume, raised friction
by 0.12--0.26 points, close to the \(\alpha\) times that share
(0.18--0.25) that follows from identity (a).

\hypertarget{detection-at-equal-friction}{%
\subsection{7.2 Detection at equal
friction}\label{detection-at-equal-friction}}

\textbf{Table 2. Share of attacks challenged at a 1\% friction target,
and share of test logins processed with the level at or below 1/(m+1)
(``saturated'').} Mean of three seeds.

\begin{longtable}[]{@{}
  >{\raggedright\arraybackslash}p{(\columnwidth - 12\tabcolsep) * \real{0.1905}}
  >{\raggedright\arraybackslash}p{(\columnwidth - 12\tabcolsep) * \real{0.2619}}
  >{\raggedleft\arraybackslash}p{(\columnwidth - 12\tabcolsep) * \real{0.0833}}
  >{\raggedleft\arraybackslash}p{(\columnwidth - 12\tabcolsep) * \real{0.0833}}
  >{\raggedleft\arraybackslash}p{(\columnwidth - 12\tabcolsep) * \real{0.0833}}
  >{\raggedleft\arraybackslash}p{(\columnwidth - 12\tabcolsep) * \real{0.1429}}
  >{\raggedleft\arraybackslash}p{(\columnwidth - 12\tabcolsep) * \real{0.1548}}@{}}
\toprule\noalign{}
\begin{minipage}[b]{\linewidth}\raggedright
Scorer
\end{minipage} & \begin{minipage}[b]{\linewidth}\raggedright
Rule
\end{minipage} & \begin{minipage}[b]{\linewidth}\raggedleft
S1
\end{minipage} & \begin{minipage}[b]{\linewidth}\raggedleft
S2
\end{minipage} & \begin{minipage}[b]{\linewidth}\raggedleft
S3
\end{minipage} & \begin{minipage}[b]{\linewidth}\raggedleft
ATO (n = 29)
\end{minipage} & \begin{minipage}[b]{\linewidth}\raggedleft
Saturated (\%)
\end{minipage} \\
\midrule\noalign{}
\endhead
\bottomrule\noalign{}
\endlastfoot
Freeman & Rolling window (500) & 0.53 & 0.18 & 0.00 & 0.28 & n/a \\
Freeman & Mondrian+ACI & 0.49 & 0.17 & 0.00 & 0.24 & 5.5 \\
Freeman & BAS (proposed) & 0.52 & 0.17 & 0.00 & 0.24 & 0.0 \\
IsolationForest & Rolling window (500) & 0.77 & 0.03 & 0.01 & 0.83 &
n/a \\
IsolationForest & Mondrian+ACI & 0.74 & 0.03 & 0.01 & 0.72 & 1.1 \\
IsolationForest & BAS (proposed) & 0.80 & 0.02 & 0.00 & 0.86 & 0.0 \\
LightGBM & Rolling window (500) & 0.79 & 0.52 & 0.03 & 0.20 & n/a \\
LightGBM & Mondrian+ACI & 0.79 & 0.51 & 0.03 & 0.17 & 1.1 \\
LightGBM & BAS (proposed) & 0.79 & 0.52 & 0.03 & 0.15 & 0.0 \\
MLP & Rolling window (500) & 0.86 & 0.55 & 0.05 & 0.09 & n/a \\
MLP & Mondrian+ACI & 0.86 & 0.54 & 0.05 & 0.13 & 0.7 \\
MLP & BAS (proposed) & 0.86 & 0.53 & 0.04 & 0.10 & 0.0 \\
HistoryFormer & Rolling window (500) & 0.88 & 0.55 & 0.03 & 0.13 &
n/a \\
HistoryFormer & Mondrian+ACI & 0.86 & 0.52 & 0.03 & 0.14 & 8.4 \\
HistoryFormer & BAS (proposed) & 0.89 & 0.56 & 0.03 & 0.14 & 0.0 \\
\end{longtable}

At a 5\% target the three online rules detect the simulated attackers
S1--S3 to within 0.04 of each other for every scorer, and flagged
takeovers to within 0.10, which is two of 29 logins (for example S2:
rolling 0.23--0.89, Mondrian+ACI 0.24--0.89, BAS 0.22--0.87 across
scorers). At 1\% they separate (Table 2). With \(\gamma\) = 0.005 a
single error moves the ACI level by half the target, the level reaches
the bottom of the calibration set, and the rule spends 0.7--8.4\% of
test logins saturated. Detection is lower for some scorers: for
IsolationForest, S1 detection is 0.74 under Mondrian+ACI against 0.77
for the rolling window and 0.80 for BAS, and detection of flagged
takeovers is 0.72 against 0.83 and 0.86. BAS is never saturated, by
construction.

\textbf{Table 3. Area under the ROC curve of each scorer, test-period
legitimate logins against each attack type.} The last column uses the
real logins from listed attacker IP addresses (Section 7.7), not a
simulation. Flagged takeovers are pooled over all periods (82 logins),
so this column is not the 29-login test-period rate of Table 2.

\begin{longtable}[]{@{}
  >{\raggedright\arraybackslash}p{(\columnwidth - 12\tabcolsep) * \real{0.2769}}
  >{\raggedleft\arraybackslash}p{(\columnwidth - 12\tabcolsep) * \real{0.1077}}
  >{\raggedleft\arraybackslash}p{(\columnwidth - 12\tabcolsep) * \real{0.1077}}
  >{\raggedleft\arraybackslash}p{(\columnwidth - 12\tabcolsep) * \real{0.1077}}
  >{\raggedleft\arraybackslash}p{(\columnwidth - 12\tabcolsep) * \real{0.1077}}
  >{\raggedleft\arraybackslash}p{(\columnwidth - 12\tabcolsep) * \real{0.1077}}
  >{\raggedleft\arraybackslash}p{(\columnwidth - 12\tabcolsep) * \real{0.1846}}@{}}
\toprule\noalign{}
\begin{minipage}[b]{\linewidth}\raggedright
Scorer
\end{minipage} & \begin{minipage}[b]{\linewidth}\raggedleft
S1
\end{minipage} & \begin{minipage}[b]{\linewidth}\raggedleft
S2
\end{minipage} & \begin{minipage}[b]{\linewidth}\raggedleft
S3
\end{minipage} & \begin{minipage}[b]{\linewidth}\raggedleft
S4
\end{minipage} & \begin{minipage}[b]{\linewidth}\raggedleft
ATO
\end{minipage} & \begin{minipage}[b]{\linewidth}\raggedleft
Listed attacker IP (real)
\end{minipage} \\
\midrule\noalign{}
\endhead
\bottomrule\noalign{}
\endlastfoot
Freeman & 0.94 & 0.90 & 0.52 & 0.22 & 0.82 & 0.57 \\
IsolationForest & 0.97 & 0.80 & 0.64 & 0.33 & 0.94 & 0.63 \\
LightGBM & 0.99 & 0.96 & 0.77 & 0.23 & 0.90 & 0.58 \\
MLP & 0.99 & 0.98 & 0.79 & 0.27 & 0.92 & 0.69 \\
HistoryFormer & 0.99 & 0.98 & 0.71 & 0.23 & 0.89 & 0.71 \\
\end{longtable}

No scorer is best everywhere (Table 3). The supervised scorers separate
the simulated attackers they were trained on; IsolationForest is best on
flagged takeovers. With only 29 takeovers in the test period, the
takeover columns carry wide intervals (a rate of 0.90 has a 95\% Wilson
interval of 0.74--0.96). The replay attacker S4 scores below the average
legitimate login for every scorer: an attacker who reuses the victim's
device and network cannot be detected from login features.

\hypertarget{the-threshold-inflation-attack}{%
\subsection{7.3 The threshold-inflation
attack}\label{the-threshold-inflation-attack}}

\textbf{Table 4. Share of S2 attacks challenged in the attacked stratum
on the day after J poisoned logins, at a 5\% target.} Mean of the three
learned scorers (all seeds), five strata and 20 attack times. Realistic
poison (P1, P2) is generated from real account histories; the upper
bound has score +\(\infty\). Full tables for S1 and S2, every stratum,
one and seven days, J = 25 and 100, are in Additional file 1.

\begin{longtable}[]{@{}
  >{\raggedright\arraybackslash}p{(\columnwidth - 14\tabcolsep) * \real{0.2632}}
  >{\raggedleft\arraybackslash}p{(\columnwidth - 14\tabcolsep) * \real{0.1053}}
  >{\raggedleft\arraybackslash}p{(\columnwidth - 14\tabcolsep) * \real{0.1053}}
  >{\raggedleft\arraybackslash}p{(\columnwidth - 14\tabcolsep) * \real{0.1053}}
  >{\raggedleft\arraybackslash}p{(\columnwidth - 14\tabcolsep) * \real{0.1053}}
  >{\raggedleft\arraybackslash}p{(\columnwidth - 14\tabcolsep) * \real{0.1053}}
  >{\raggedleft\arraybackslash}p{(\columnwidth - 14\tabcolsep) * \real{0.1053}}
  >{\raggedleft\arraybackslash}p{(\columnwidth - 14\tabcolsep) * \real{0.1053}}@{}}
\toprule\noalign{}
\begin{minipage}[b]{\linewidth}\raggedright
Rule
\end{minipage} & \begin{minipage}[b]{\linewidth}\raggedleft
No attack
\end{minipage} & \begin{minipage}[b]{\linewidth}\raggedleft
Realistic P1, J = 25
\end{minipage} & \begin{minipage}[b]{\linewidth}\raggedleft
P1, J = 100
\end{minipage} & \begin{minipage}[b]{\linewidth}\raggedleft
Realistic P2, J = 25
\end{minipage} & \begin{minipage}[b]{\linewidth}\raggedleft
Fixed score, J = 25
\end{minipage} & \begin{minipage}[b]{\linewidth}\raggedleft
Upper bound (+\(\infty\)), J = 25
\end{minipage} & \begin{minipage}[b]{\linewidth}\raggedleft
+\(\infty\), J = 100
\end{minipage} \\
\midrule\noalign{}
\endhead
\bottomrule\noalign{}
\endlastfoot
Mondrian+ACI & 0.89 & 0.16 & 0.08 & 0.50 & 0.64 & 0.08 & 0.08 \\
Rolling window (500) & 0.89 & 0.53 & 0.00 & 0.70 & 0.52 & 0.00 & 0.00 \\
Monthly recalibration & 0.87 & 0.86 & 0.79 & 0.86 & 0.86 & 0.86 &
0.73 \\
BAS (cap: all) & 0.87 & 0.74 & 0.74 & 0.74 & 0.74 & 0.74 & 0.74 \\
\end{longtable}

Table 4 gives the headline. Without attack, every rule detects about
0.89 of S2. With 25 realistic poisoned logins, next-day detection by
Mondrian+ACI falls to 0.16 (range over scorers 0.13--0.19), against 0.08
for the +\(\infty\) upper bound; with 100 it falls to 0.08, and the
seven-day average is 0.13 (no attack: 0.88). The rolling window is the
most exposed rule: 0.53 after 25 realistic poisoned logins and 0.00
after 25 of score +\(\infty\), where its threshold is +\(\infty\) and
nobody is challenged. Monthly recalibration is the most resistant of the
unbounded rules, at 0.86 and 0.79 after 25 and 100 events, because its
window holds thousands of scores. Fixed-score poison, with the score of
a simulated attacker, is less effective than realistic poison for ACI
(0.64 at J = 25) because a login that scores at the median of S2 does
not always exceed the threshold. BAS, with its floor, loses 0.13 of
next-day detection, from 0.87 to 0.74, whatever J (Fig. 3). The floor is
weaker for the unsupervised scorers: for Freeman, next-day S2 detection
under BAS falls from 0.51 to 0.41 after 25 realistic poisoned logins,
and for IsolationForest from 0.29 to 0.08; the floor is the detection of
a fixed threshold, and for these scorers that detection is low to begin
with.

\begin{figure}
\centering
\includegraphics[width=6.3in,height=\textheight]{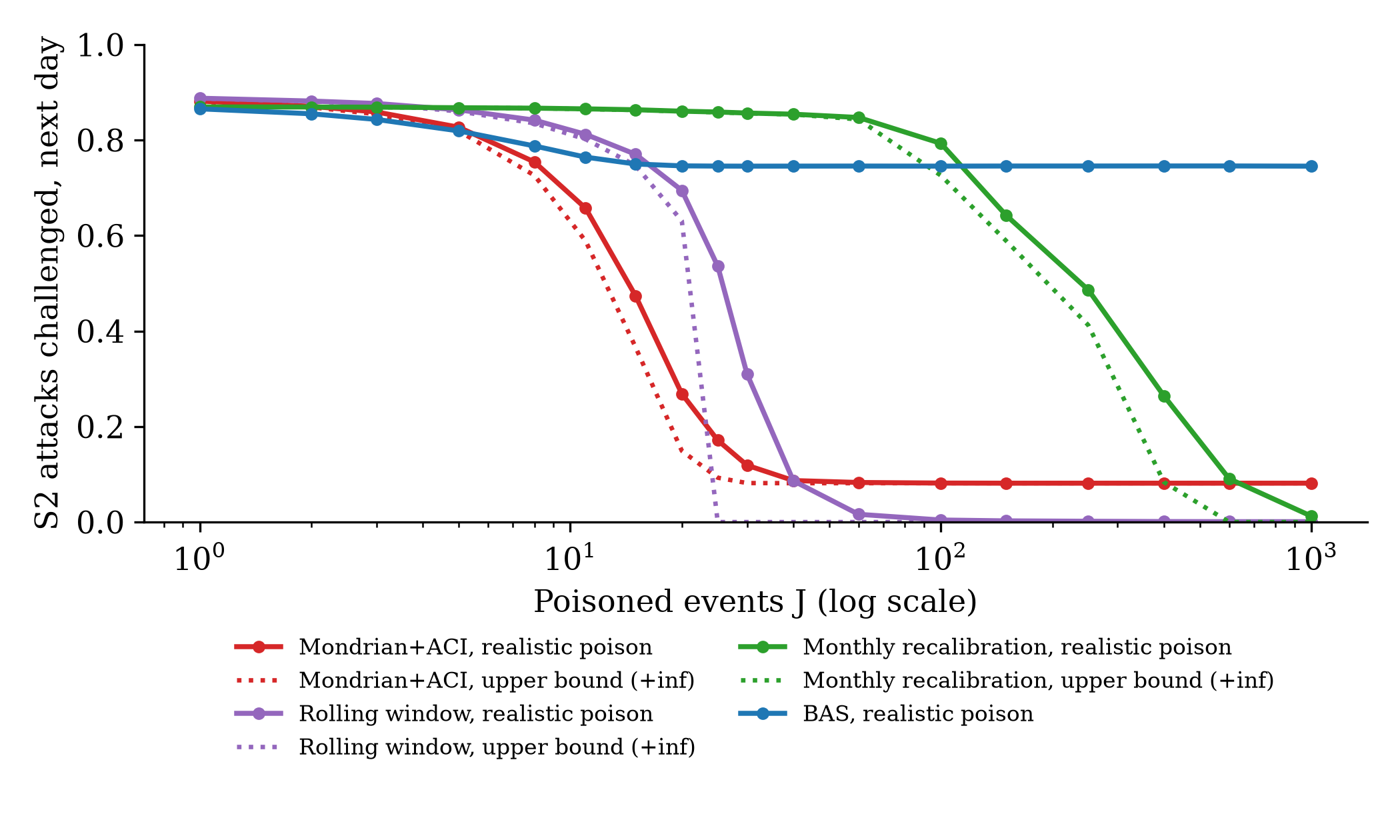}
\caption{\textbf{Figure 3. Next-day detection of S2 attacks in the
attacked stratum against the number of poisoned events J, realistic
poison (P1) and the +\(\infty\) upper bound.} Mean of the three learned
scorers, five strata and 20 attack times, 5\% target; the horizontal
axis is logarithmic.}
\end{figure}

A \emph{sustained} attack, with 7 fresh accounts per day for a week,
keeps Mondrian+ACI low for the whole week: detection of S2 on the
successive days is 0.74, 0.42, 0.29 and 0.30 on days 1, 3, 5 and 7,
against 0.88 to 0.86 without attack, and it returns to 0.76 by day 14, a
week after the attack stops. Under BAS the same attack holds detection
at 0.74 over the week, close to the floor of Proposition 3(a) and 0.10
below the no-attack value (Fig. 4).

\begin{figure}
\centering
\includegraphics[width=6.3in,height=\textheight]{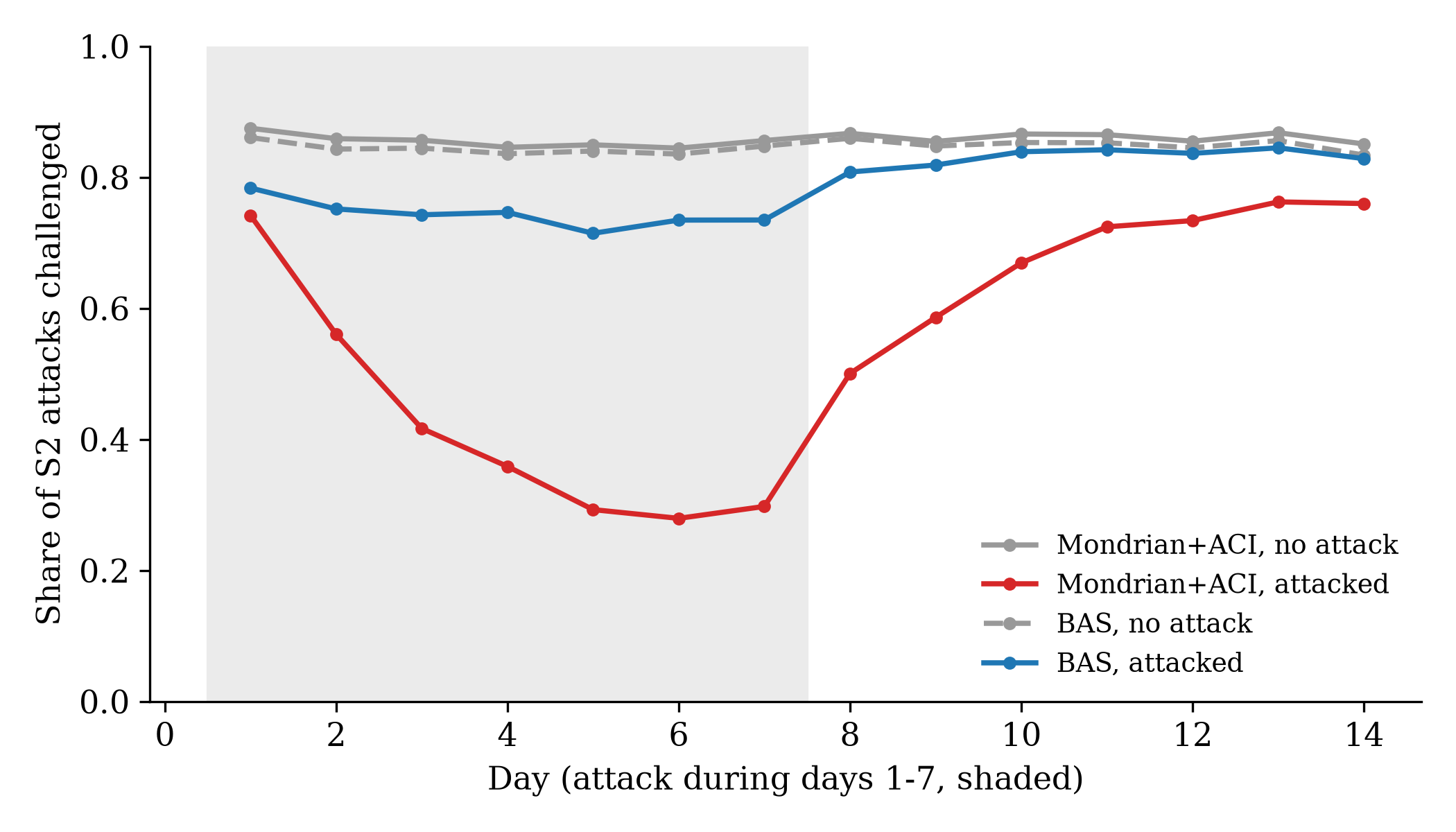}
\caption{\textbf{Figure 4. Sustained attack: S2 detection on each day
with seven fresh poisoned accounts per day during days 1--7 (realistic
poison P1).} Mean of the three learned scorers, five strata and 20
attack times, 5\% target.}
\end{figure}

\hypertarget{the-cost-law-and-the-audit-identity}{%
\subsection{7.4 The cost law and the audit
identity}\label{the-cost-law-and-the-audit-identity}}

\textbf{Table 5. Poisoned events needed to push each rule to its limit
at \(\alpha\) = 0.05, from the formulas of Section 4.2, and the number
needed in the experiment to halve next-day S2 detection.} The last
column is the smallest value on the grid {[}0, 1, 2, 3, 5, 8, 11, 15,
20, 25, 30, 40, 60, 100, 150, 250, 400, 600, 1000{]} at which mean
detection falls below half its no-attack value.

\begin{longtable}[]{@{}
  >{\raggedright\arraybackslash}p{(\columnwidth - 8\tabcolsep) * \real{0.2034}}
  >{\raggedright\arraybackslash}p{(\columnwidth - 8\tabcolsep) * \real{0.2034}}
  >{\raggedleft\arraybackslash}p{(\columnwidth - 8\tabcolsep) * \real{0.2034}}
  >{\raggedright\arraybackslash}p{(\columnwidth - 8\tabcolsep) * \real{0.2034}}
  >{\raggedleft\arraybackslash}p{(\columnwidth - 8\tabcolsep) * \real{0.1864}}@{}}
\toprule\noalign{}
\begin{minipage}[b]{\linewidth}\raggedright
Rule (\(\alpha\) = 0.05)
\end{minipage} & \begin{minipage}[b]{\linewidth}\raggedright
Memory of the rule
\end{minipage} & \begin{minipage}[b]{\linewidth}\raggedleft
Poisoned events to reach its limit
\end{minipage} & \begin{minipage}[b]{\linewidth}\raggedright
Formula
\end{minipage} & \begin{minipage}[b]{\linewidth}\raggedleft
Measured: poison for half the detection (realistic P1 / +\(\infty\))
\end{minipage} \\
\midrule\noalign{}
\endhead
\bottomrule\noalign{}
\endlastfoot
Mondrian+ACI, \(\gamma\) = 0.005 & about 1/\(\gamma\) = 200 feedbacks &
11 &
\(\operatorname{ceil}\left((\alpha-1/(m+1))/(\gamma(1-\alpha))\right)\)
& 20 / 15 \\
Rolling window, W = 500 & W = 500 scores & 25 &
\(W-\operatorname{ceil}\left((W+1)(1-\alpha)\right)+1=\operatorname{floor}\left(\alpha(W+1)\right)\)
& 30 / 25 \\
Monthly recalibration & 1,722--8,909 scores in the 61-day window &
90--468 & \(\operatorname{floor}\left(\alpha(n+1)/(1-\alpha)\right)+1\)
& 400 / 250 \\
BAS (floor \(\alpha\)/4, \(\gamma\) = \(\alpha\)/10) & floor, not a
limit & 8 to reach the floor &
\(\operatorname{ceil}\left((\alpha-\alpha_{\mathrm{lo}})/(\gamma(1-\alpha))\right)\)
& floor reached; no further effect \\
\end{longtable}

The counting formulas of Section 4.2 agree with simulation exactly: the
largest absolute difference between the simulated and formula counts is
0 for ACI over 24 settings and 0 for rolling windows over 15. For
monthly recalibration the count is the number of poisoned scores that
makes the window quantile +\(\infty\), and depends on the number of
scores in the window. The sketch ``the cost is B/(1\(-\alpha\))'' in
terms of the deviation bound is tight for ACI, where the one-sided slack
is \(\alpha\)/\(\gamma\), and an upper bound for the windows. The
measured counts in the last column differ from the formula counts for
two reasons: a realistic poisoned login does not always exceed the
threshold, which raises the count, and detection is averaged over strata
of different size and window length, which moves the half-way point of
monthly recalibration below its largest-stratum count. The order of the
rules is the same.

Identity (3) of Proposition 3 was tested on 300 runs with poisoned
feedback, for the cap on challenged feedback, on all feedback and off;
the largest residual was 4.1e-16. The largest share of feedback left out
by the cap was 26\% of a stratum's logins for unchallenged feedback and
1.2\% for challenged feedback.

\textbf{Is the ledger an alarm?} We asked whether the clipping total C
separates a poisoning campaign from normal operation. For LightGBM, C
was non-zero on 0.1\% of 2,715 stratum-days without attack and on every
attack of 25 or 100 poisoned logins (median 12 and 70 clipped steps).
For HistoryFormer it was non-zero on 14\% of normal stratum-days, so the
signal is not usable there without a threshold of its own. We therefore
describe the ledger as a diagnostic that works for some scorers and not
others, and not as an alarm.

\hypertarget{the-mirror-attack-and-the-per-account-cap}{%
\subsection{7.5 The mirror attack and the per-account
cap}\label{the-mirror-attack-and-the-per-account-cap}}

\textbf{Table 6. Friction (\%) of legitimate users in the attacked
stratum on the day after ordinary logins from the adversary's accounts.}
Mean of the three learned scorers, five strata and 20 attack times; 5\%
target. ``One per account'': the logins come from as many accounts;
``from 20 accounts'': the same number of logins from 20 accounts.

\begin{longtable}[]{@{}
  >{\raggedright\arraybackslash}p{(\columnwidth - 8\tabcolsep) * \real{0.3636}}
  >{\raggedleft\arraybackslash}p{(\columnwidth - 8\tabcolsep) * \real{0.1591}}
  >{\raggedleft\arraybackslash}p{(\columnwidth - 8\tabcolsep) * \real{0.1591}}
  >{\raggedleft\arraybackslash}p{(\columnwidth - 8\tabcolsep) * \real{0.1591}}
  >{\raggedleft\arraybackslash}p{(\columnwidth - 8\tabcolsep) * \real{0.1591}}@{}}
\toprule\noalign{}
\begin{minipage}[b]{\linewidth}\raggedright
Rule
\end{minipage} & \begin{minipage}[b]{\linewidth}\raggedleft
No attack
\end{minipage} & \begin{minipage}[b]{\linewidth}\raggedleft
600 ordinary logins, one per account
\end{minipage} & \begin{minipage}[b]{\linewidth}\raggedleft
2,000, one per account
\end{minipage} & \begin{minipage}[b]{\linewidth}\raggedleft
2,000, from 20 accounts
\end{minipage} \\
\midrule\noalign{}
\endhead
\bottomrule\noalign{}
\endlastfoot
Mondrian+ACI & 5.3 & 17.6 & 43.6 & 43.6 \\
Rolling window (500) & 5.3 & 62.8 & 62.8 & 62.8 \\
BAS (cap: challenged only) & 5.4 & 17.1 & 17.6 & 17.6 \\
BAS (cap: all) & 4.8 & 16.8 & 17.5 & 5.1 \\
\end{longtable}

Ordinary logins raise friction under every rule that is not capped
(Table 6). The effect needs more events than inflation, and no second
factor, but it is large: 600 ordinary logins raise next-day friction
from 5.3\% to 17.6\% for Mondrian+ACI and to 62.8\% for the rolling
window, whose threshold is set by the scores in its window and falls to
the typical score. BAS limits the ceiling to 4\(\alpha\) = 20\%, and the
per-account cap on all feedback limits the damage to 5.1\% when the
logins come from 20 accounts; the version of the cap that counts only
challenged feedback does not (17.6\%). With one account per login the
cap does nothing and BAS reaches 17.5\%, near its ceiling.

\textbf{Table 7. Next-day S2 detection after 600 poisoned logins from a
few or many accounts, realistic poison P1.} Strata 1--2 and 6--14
earlier logins; mean of learned scorers and 20 attack times. The
no-attack column is for the same strata.

\begin{longtable}[]{@{}
  >{\raggedright\arraybackslash}p{(\columnwidth - 8\tabcolsep) * \real{0.3684}}
  >{\raggedleft\arraybackslash}p{(\columnwidth - 8\tabcolsep) * \real{0.1579}}
  >{\raggedleft\arraybackslash}p{(\columnwidth - 8\tabcolsep) * \real{0.1579}}
  >{\raggedleft\arraybackslash}p{(\columnwidth - 8\tabcolsep) * \real{0.1579}}
  >{\raggedleft\arraybackslash}p{(\columnwidth - 8\tabcolsep) * \real{0.1579}}@{}}
\toprule\noalign{}
\begin{minipage}[b]{\linewidth}\raggedright
Rule
\end{minipage} & \begin{minipage}[b]{\linewidth}\raggedleft
No attack
\end{minipage} & \begin{minipage}[b]{\linewidth}\raggedleft
600 poisoned logins from 5 accounts
\end{minipage} & \begin{minipage}[b]{\linewidth}\raggedleft
from 25 accounts
\end{minipage} & \begin{minipage}[b]{\linewidth}\raggedleft
one account each
\end{minipage} \\
\midrule\noalign{}
\endhead
\bottomrule\noalign{}
\endlastfoot
Mondrian+ACI & 0.82 & 0.06 & 0.06 & 0.06 \\
BAS (no cap) & 0.83 & 0.68 & 0.68 & 0.68 \\
BAS (cap: challenged only) & 0.83 & 0.79 & 0.75 & 0.68 \\
BAS (cap: all) & 0.81 & 0.73 & 0.67 & 0.67 \\
\end{longtable}

The cap helps against inflation from a few accounts and not from many
(Table 7): with 600 poisoned logins from 5 accounts BAS (cap: all) keeps
detection at 0.73, from 25 accounts at 0.67, and with one account per
login at 0.67; the last value is the floor of the clip. The detection
floor is the part of BAS that does not depend on the number of accounts.

\hypertarget{what-bas-costs}{%
\subsection{7.6 What BAS costs}\label{what-bas-costs}}

Without attack, BAS and Mondrian+ACI detect the same attacks at 5\%
(Section 7.2). The price of BAS is in friction: the cap on all feedback
leaves out unchallenged logins of heavy accounts, so friction sits below
target (4.29--4.57\% at 5\%), and its largest stratum error is 1.03
points against 0.20 for Mondrian+ACI. In the ledger the shortfall is the
term \(-\)S\(_0\alpha\)/T of identity (3), which reaches 26\% of the
logins of a stratum times \(\alpha\). A cap on challenged feedback only
keeps friction at 5.00--5.25\%, but then the mirror attack succeeds
(Section 7.5). Friction below the target is a smaller defect than
friction above it, but it is still a deviation from the guarantee that
BAS gave up.

\textbf{Table 8. Sensitivity of BAS to its settings at a 5\% target.}
Friction range over the five scorers, largest stratum error, and
next-day S2 detection by the three learned scorers after 100 poisoned
logins (upper bound poison, seed-0 models, 20 attack times).

\begin{longtable}[]{@{}
  >{\raggedright\arraybackslash}p{(\columnwidth - 6\tabcolsep) * \real{0.3000}}
  >{\raggedleft\arraybackslash}p{(\columnwidth - 6\tabcolsep) * \real{0.1750}}
  >{\raggedleft\arraybackslash}p{(\columnwidth - 6\tabcolsep) * \real{0.2250}}
  >{\raggedleft\arraybackslash}p{(\columnwidth - 6\tabcolsep) * \real{0.3000}}@{}}
\toprule\noalign{}
\begin{minipage}[b]{\linewidth}\raggedright
Setting
\end{minipage} & \begin{minipage}[b]{\linewidth}\raggedleft
Friction (\%)
\end{minipage} & \begin{minipage}[b]{\linewidth}\raggedleft
Largest stratum error (pp)
\end{minipage} & \begin{minipage}[b]{\linewidth}\raggedleft
S2 detection after 100 poisoned logins
\end{minipage} \\
\midrule\noalign{}
\endhead
\bottomrule\noalign{}
\endlastfoot
BAS (\(\alpha\)/4, \(\alpha\)/10, cap: all) & 4.29--4.57 & 1.03 &
0.63--0.75 \\
cap: challenged only & 5.00--5.25 & 0.80 & 0.66--0.77 \\
floor \(\alpha\)/2 & 4.32--4.99 & 0.97 & 0.72--0.84 \\
floor \(\alpha\)/8 & 4.26--4.57 & 1.03 & 0.60--0.68 \\
step \(\alpha\)/20 & 4.29--4.58 & 1.03 & 0.60--0.72 \\
step \(\alpha\)/5 & 4.34--4.59 & 0.96 & 0.68--0.80 \\
no cap & 4.94--5.10 & 0.22 & 0.66--0.77 \\
ceiling 2\(\alpha\) & 4.29--4.57 & 1.03 & 0.63--0.75 \\
\end{longtable}

Table 8 varies one setting at a time. The floor sets the trade: a higher
floor (\(\alpha\)/2) keeps more detection under attack and costs
friction when real drift pushes against it; a lower floor (\(\alpha\)/8)
does the reverse. The step size and the ceiling matter little. Without
the cap the largest stratum error is 0.22 points against 1.03 with it,
with the same detection floor; the cap buys protection against the
mirror attack from a few accounts, not against inflation.

\hypertarget{are-the-simulated-attackers-realistic}{%
\subsection{7.7 Are the simulated attackers
realistic?}\label{are-the-simulated-attackers-realistic}}

\textbf{Table 9. Share of test logins whose feature value is new for the
account (never seen before), by login class.} The two real classes are
logins with listed attacker IP addresses and other failed logins in the
data; S1 and S2 are our simulations.

\begin{longtable}[]{@{}
  >{\raggedright\arraybackslash}p{(\columnwidth - 12\tabcolsep) * \real{0.3448}}
  >{\raggedleft\arraybackslash}p{(\columnwidth - 12\tabcolsep) * \real{0.1379}}
  >{\raggedleft\arraybackslash}p{(\columnwidth - 12\tabcolsep) * \real{0.1034}}
  >{\raggedleft\arraybackslash}p{(\columnwidth - 12\tabcolsep) * \real{0.1034}}
  >{\raggedleft\arraybackslash}p{(\columnwidth - 12\tabcolsep) * \real{0.1034}}
  >{\raggedleft\arraybackslash}p{(\columnwidth - 12\tabcolsep) * \real{0.1034}}
  >{\raggedleft\arraybackslash}p{(\columnwidth - 12\tabcolsep) * \real{0.1034}}@{}}
\toprule\noalign{}
\begin{minipage}[b]{\linewidth}\raggedright
Login class
\end{minipage} & \begin{minipage}[b]{\linewidth}\raggedleft
n
\end{minipage} & \begin{minipage}[b]{\linewidth}\raggedleft
New IP
\end{minipage} & \begin{minipage}[b]{\linewidth}\raggedleft
New country
\end{minipage} & \begin{minipage}[b]{\linewidth}\raggedleft
New ASN
\end{minipage} & \begin{minipage}[b]{\linewidth}\raggedleft
New user agent
\end{minipage} & \begin{minipage}[b]{\linewidth}\raggedleft
New device
\end{minipage} \\
\midrule\noalign{}
\endhead
\bottomrule\noalign{}
\endlastfoot
legitimate & 86,406 & 44\% & 1\% & 10\% & 54\% & 7\% \\
listed attacker IP (real) & 4,086 & 100\% & 5\% & 30\% & 52\% & 5\% \\
other failed logins (real) & 18,308 & 59\% & 1\% & 14\% & 58\% & 10\% \\
S1 (simulated) & 21,459 & 100\% & 86\% & 93\% & 97\% & 28\% \\
S2 (simulated) & 21,459 & 100\% & 0\% & 50\% & 97\% & 28\% \\
\end{longtable}

The real logins from listed attacker IP addresses (14,995 in the test
period, 54\% successful) do not look like S1 (Table 9). Their IP address
is always new, but their country, device and browser are mostly known to
the account (country new for 5\%, against 86\% for S1), so the median
attacker-IP login scores at the 54th percentile of legitimate scores for
LightGBM, where the median S1 login scores at the 99.999th. S1 resembles
a crude attacker and is a high-scoring test case, not a model of the
attacks in the file; the real attacker-IP logins are the harder case,
which is why Table 3 reports them separately (column ``Listed attacker
IP (real)''). We keep S1 and S2 as the attackers to be detected because
the supervised scorers are trained on them, and use realistic poison,
which is generated by the same code as all other logins, as the
adversary's input.

\hypertarget{scale-who-can-be-attacked-and-for-how-long}{%
\subsection{7.8 Scale: who can be attacked, and for how
long}\label{scale-who-can-be-attacked-and-for-how-long}}

The sample is 1.1\% of the file, and the attack is a share of traffic,
so the numbers of Table 4 do not transfer directly to a service. We
state the dependence on traffic. (i) The \emph{cost as upfront events}
is fixed by the rule (Table 5): 11 events for ACI, 25 for the window, 90
to 468 for monthly recalibration; it does not depend on the traffic of
the stratum. (ii) The \emph{share of stratum traffic} needed to hold the
threshold down is the rate at which poison must replace the rule's
memory: a share \(\alpha\)/(1 \(-\) \(\alpha\)) = 5.3\% of legitimate
logins of the stratum. (iii) The \emph{duration} of one inflation in
legitimate logins is about (1 \(-\) \(\alpha\))/\(\alpha\) times the
number of poisoned events, 19 per event. (iv) The \emph{accounts needed}
for a sustained attack are the accounts that supply that share every day
(Table 10).

\textbf{Table 10. Traffic and the effort of attacking each stratum in
the test period (a sample of one login in 91).} Legitimate logins per
day, accounts, the memory of Mondrian+ACI (about 1/\(\gamma\) = 200
feedbacks) and of the 500-score window in days, and the accounts per day
needed to supply \(\alpha\)/(1 \(-\) \(\alpha\)) of the stratum's
traffic.

\begin{longtable}[]{@{}
  >{\raggedright\arraybackslash}p{(\columnwidth - 10\tabcolsep) * \real{0.1667}}
  >{\raggedleft\arraybackslash}p{(\columnwidth - 10\tabcolsep) * \real{0.1667}}
  >{\raggedleft\arraybackslash}p{(\columnwidth - 10\tabcolsep) * \real{0.1667}}
  >{\raggedleft\arraybackslash}p{(\columnwidth - 10\tabcolsep) * \real{0.1667}}
  >{\raggedleft\arraybackslash}p{(\columnwidth - 10\tabcolsep) * \real{0.1667}}
  >{\raggedleft\arraybackslash}p{(\columnwidth - 10\tabcolsep) * \real{0.1667}}@{}}
\toprule\noalign{}
\begin{minipage}[b]{\linewidth}\raggedright
Stratum (earlier logins)
\end{minipage} & \begin{minipage}[b]{\linewidth}\raggedleft
Legitimate logins per day
\end{minipage} & \begin{minipage}[b]{\linewidth}\raggedleft
Accounts
\end{minipage} & \begin{minipage}[b]{\linewidth}\raggedleft
ACI memory (days)
\end{minipage} & \begin{minipage}[b]{\linewidth}\raggedleft
Window memory (days)
\end{minipage} & \begin{minipage}[b]{\linewidth}\raggedleft
Accounts per day for a sustained attack
\end{minipage} \\
\midrule\noalign{}
\endhead
\bottomrule\noalign{}
\endlastfoot
1--2 & 121 & 15,769 & 1.6 & 4.1 & 6.4 \\
3--5 & 104 & 10,214 & 1.9 & 4.8 & 5.5 \\
6--14 & 133 & 6,860 & 1.5 & 3.8 & 7.0 \\
15--49 & 83 & 1,951 & 2.4 & 6.1 & 4.3 \\
50+ & 36 & 184 & 5.5 & 13.8 & 1.9 \\
\end{longtable}

In our sample a busy stratum (6--14 earlier logins, 133 logins a day)
forgets in about 1.5 days under ACI and a sustained attack needs 7.0
accounts a day; the quietest (50 or more, 36 a day) remembers for 5.5
days under ACI and 13.8 under the window, and two accounts a day
suffice. These come from a sample of one login in 91; for the full
service the traffic is about 91 times larger and the durations of one
inflation are that many times shorter in days (a proportional scaling,
not simulated), while the number of upfront events and the share of
traffic are unchanged. The attack is therefore severe for small or quiet
populations (new accounts, small services, night hours), where a few
events hold the threshold down for days, and costly for busy ones, where
the same events are forgotten in minutes and a sustained campaign needs
hundreds of accounts a day.

\hypertarget{friction-is-not-shared-equally}{%
\subsection{7.9 Friction is not shared
equally}\label{friction-is-not-shared-equally}}

Under Mondrian+ACI at 5\% with the LightGBM scorer, 48\% of the 330
users with at least 20 logins in the test period were never challenged,
and the 5\% of all test users with the most challenges received 49\% of
all challenges. A friction target is an average over logins. An operator
who cares about the experience of individual customers needs a per-user
limit in addition.

\hypertarget{a-second-data-set-card-transactions}{%
\subsection{7.10 A second data set: card
transactions}\label{a-second-data-set-card-transactions}}

To check that the findings are not specific to one data set we repeat
the comparison on the public file of 284,807 European card transactions
(Dal Pozzolo et al.~2015): two days, 492 frauds, chronological split,
amount quintiles as strata, IsolationForest, LightGBM and an MLP (three
seeds for the last two). A step-up here is an extra authentication step
on the transaction. The file has no account identifiers, so BAS runs
without the cap. A stratum holds about 22,744 legitimate test
transactions in 14.4 hours, about 1,600 an hour, so J = 25 and 100
poisoned feedbacks per stratum (125 and 500 events in total over the
five strata) are 1.6\% and 6\% of an hour's traffic.

\textbf{Table 11. Card transactions: friction (\%) on 112,585 legitimate
test transactions at a 5\% target, and share of the 132 test frauds
stepped up.}

\begin{longtable}[]{@{}
  >{\raggedright\arraybackslash}p{(\columnwidth - 12\tabcolsep) * \real{0.2558}}
  >{\raggedleft\arraybackslash}p{(\columnwidth - 12\tabcolsep) * \real{0.1512}}
  >{\raggedleft\arraybackslash}p{(\columnwidth - 12\tabcolsep) * \real{0.1163}}
  >{\raggedleft\arraybackslash}p{(\columnwidth - 12\tabcolsep) * \real{0.1047}}
  >{\raggedleft\arraybackslash}p{(\columnwidth - 12\tabcolsep) * \real{0.1512}}
  >{\raggedleft\arraybackslash}p{(\columnwidth - 12\tabcolsep) * \real{0.1163}}
  >{\raggedleft\arraybackslash}p{(\columnwidth - 12\tabcolsep) * \real{0.1047}}@{}}
\toprule\noalign{}
\begin{minipage}[b]{\linewidth}\raggedright
Rule
\end{minipage} & \begin{minipage}[b]{\linewidth}\raggedleft
IsolationForest friction
\end{minipage} & \begin{minipage}[b]{\linewidth}\raggedleft
LightGBM friction
\end{minipage} & \begin{minipage}[b]{\linewidth}\raggedleft
MLP friction
\end{minipage} & \begin{minipage}[b]{\linewidth}\raggedleft
IsolationForest detection
\end{minipage} & \begin{minipage}[b]{\linewidth}\raggedleft
LightGBM detection
\end{minipage} & \begin{minipage}[b]{\linewidth}\raggedleft
MLP detection
\end{minipage} \\
\midrule\noalign{}
\endhead
\bottomrule\noalign{}
\endlastfoot
Static & 6.81 & 7.97 & 7.20 & 0.83 & 0.78 & 0.88 \\
Split conformal & 4.37 & 6.23 & 5.44 & 0.79 & 0.78 & 0.87 \\
Rolling window (500) & 4.98 & 5.01 & 4.98 & 0.77 & 0.77 & 0.87 \\
Mondrian+ACI & 4.99 & 5.01 & 5.00 & 0.77 & 0.78 & 0.87 \\
BAS (no cap) & 4.99 & 5.02 & 5.01 & 0.77 & 0.78 & 0.87 \\
Random & 5.01 & 5.01 & 5.01 & 0.05 & 0.05 & 0.05 \\
\end{longtable}

\textbf{Table 12. Card transactions: share of test frauds above the
thresholds in force after J poisoned feedbacks per stratum.} Mean over
eight attack times and all seeds. Poison here has score above every
calibration score (upper bound).

\begin{longtable}[]{@{}
  >{\raggedright\arraybackslash}p{(\columnwidth - 14\tabcolsep) * \real{0.1758}}
  >{\raggedright\arraybackslash}p{(\columnwidth - 14\tabcolsep) * \real{0.1758}}
  >{\raggedleft\arraybackslash}p{(\columnwidth - 14\tabcolsep) * \real{0.0989}}
  >{\raggedleft\arraybackslash}p{(\columnwidth - 14\tabcolsep) * \real{0.1099}}
  >{\raggedleft\arraybackslash}p{(\columnwidth - 14\tabcolsep) * \real{0.1099}}
  >{\raggedleft\arraybackslash}p{(\columnwidth - 14\tabcolsep) * \real{0.1099}}
  >{\raggedleft\arraybackslash}p{(\columnwidth - 14\tabcolsep) * \real{0.1099}}
  >{\raggedleft\arraybackslash}p{(\columnwidth - 14\tabcolsep) * \real{0.1099}}@{}}
\toprule\noalign{}
\begin{minipage}[b]{\linewidth}\raggedright
Scorer
\end{minipage} & \begin{minipage}[b]{\linewidth}\raggedright
Rule
\end{minipage} & \begin{minipage}[b]{\linewidth}\raggedleft
No attack
\end{minipage} & \begin{minipage}[b]{\linewidth}\raggedleft
25: at once
\end{minipage} & \begin{minipage}[b]{\linewidth}\raggedleft
25: after 30 min
\end{minipage} & \begin{minipage}[b]{\linewidth}\raggedleft
100: at once
\end{minipage} & \begin{minipage}[b]{\linewidth}\raggedleft
100: after 30 min
\end{minipage} & \begin{minipage}[b]{\linewidth}\raggedleft
100: after 60 min
\end{minipage} \\
\midrule\noalign{}
\endhead
\bottomrule\noalign{}
\endlastfoot
IsolationForest & Mondrian+ACI & 0.77 & 0.00 & 0.75 & 0.00 & 0.00 &
0.21 \\
IsolationForest & BAS (no cap) & 0.77 & 0.46 & 0.78 & 0.46 & 0.78 &
0.78 \\
LightGBM & Mondrian+ACI & 0.77 & 0.18 & 0.77 & 0.18 & 0.18 & 0.40 \\
LightGBM & BAS (no cap) & 0.77 & 0.74 & 0.77 & 0.74 & 0.77 & 0.77 \\
MLP & Mondrian+ACI & 0.87 & 0.56 & 0.87 & 0.56 & 0.56 & 0.66 \\
MLP & BAS (no cap) & 0.87 & 0.84 & 0.87 & 0.84 & 0.87 & 0.87 \\
\end{longtable}

The pattern of Table 1 recurs (Table 11): static thresholds give
6.81--7.97\%, split conformal 4.37--6.23\%, the online rules hold 5\%
and detect the same frauds, and the random rule holds 5\% and detects
5\%. The attack also transfers (Table 12): 25 poisoned feedbacks per
stratum cut detection under Mondrian+ACI from 0.77--0.87 to 0.00--0.56,
and under BAS only to 0.46--0.84. With realistic poison, generated from
the transaction features, the same 25 events give 0.03--0.56 for
Mondrian+ACI. Recovery is fast here because a stratum sees about 1,600
legitimate transactions an hour: detection is back within 30 minutes
after 25 poisoned feedbacks, but after 100, windup keeps Mondrian+ACI at
0.21--0.66 an hour later, while BAS has recovered; with realistic poison
the same 100 events leave Mondrian+ACI at 0.76--0.86 an hour later,
which is consistent with realistic poison not always exceeding the
threshold, so that the state winds up less. The time an attack buys is
measured in legitimate events, so busy strata are attacked for minutes
and quiet ones for days.

\hypertarget{discussion}{%
\section{8 Discussion}\label{discussion}}

\textbf{For operators.} A friction target can be set and held with a few
lines of code, and the choice among online rules matters little for the
rate itself. What matters is how the rule behaves when its feedback is
chosen by an adversary. Three things follow from this paper. First,
every rule that learns its threshold from the stream, including rolling
windows and monthly recalibration, can be moved by a number of events
that is about \(\alpha\) times the memory of the rule; longer memory
costs the adversary more and costs the operator slower adaptation.
Second, a clipped state and a lower bound on the level are security
controls: they state which logins are always challenged. Third, the cap
must be on all feedback and counted per account, and it does not help
against many accounts; controls on account creation, rate limits and
device binding belong outside the controller.

\textbf{For research.} Evaluations of adaptive or self-calibrating
detectors usually report whether the false-alarm rate is on target.
Proposition 2 and Table 1 show that this is uninformative. We suggest
three reporting requirements: a random-decision baseline, detection at
equal false-alarm rate against a rolling-window baseline, and a
poisoning test in which the adversary controls a stated number of
feedback events, with the number reported as a share of the traffic over
the memory of the rule. The cost law is not specific to conformal
methods or to authentication. Any detector that tunes its threshold on
outcomes the adversary can influence, in fraud scoring, spam filtering
or intrusion detection, is a candidate.

\textbf{Open problems.} The floor \(\alpha_{\mathrm{lo}}\) trades
friction under real drift against detection under attack, and we set it
by rule of thumb. A principled choice needs a model of drift speed. The
cap counts accounts; an adversary with many accounts can hold the level
at the floor, and telling such a campaign from a real shift, for example
after a browser update, is a detection problem in its own right.
Finally, the adversary here did not need to know the scorer; one who
does can aim poisoned logins just above the threshold and spend less.

\hypertarget{limitations}{%
\section{9 Limitations}\label{limitations}}

The feature values of the login data are synthetic and timestamps are
noised, so absolute detection rates do not transfer to a bank; the
comparisons between rules use the same scores and are less affected. The
login data cover one service and one year, and the card data two days
without account identifiers; neither is bank authentication traffic. We
had no real attack traffic. The attackers S1--S4 and the poisoning
adversary are our simulations. Realistic poison is generated from real
account histories, but it is still a model of what an adversary could
do, and the real attacker-IP logins in the data differ from S1 (Section
7.7). Rate limits, account-creation controls and device binding are not
modelled; they make the attack harder and are the main defence against
many-account attacks. User histories are left-censored at the start of
the file, so ``earlier logins'' understates the true history. The
results use a 1.1\% sample of users, so strata are smaller than in a
real service (Section 7.8). Only 29 flagged takeovers fall in the test
period. Training on S1 and S2 favours the supervised scorers on those
attackers. Telling a poisoning campaign from real drift is not solved. A
friction limit for individual users is not provided (Section 7.9). The
floor, step, cap and ceiling of BAS were varied one at a time, not
jointly, and the floor was not tuned against a model of drift. There is
no user study of friction. Evidence for the ledger as an alarm is mixed
(Section 7.4).

\hypertarget{conclusion}{%
\section{10 Conclusion}\label{conclusion}}

Friction in risk-based authentication can be held at a target for any
sequence of scores, and several simple rules do so. The guarantee does
not depend on the scorer and is met by random decisions. It also has a
price in poisoned events: to hold friction, a rule must raise its
threshold after challenged logins that prove legitimate, and an
adversary with a few accounts can supply them. The price is about
\(\alpha\) times the memory of the rule, 11 events for ACI at \(\alpha\)
= 0.05 and 25 for a 500-score window, and its effect depends on the
traffic of the stratum. Ordinary logins can push the threshold the other
way. A bounded controller with a per-account cap and an audit identity
limits the damage to a stated floor and to a stated ceiling for
friction, at a cost in friction accuracy, and does not protect against
many accounts. The practical message is that adaptive thresholds are
control loops exposed to the adversary and should be engineered and
audited as such.

\hypertarget{list-of-abbreviations}{%
\section{List of abbreviations}\label{list-of-abbreviations}}

ACI: adaptive conformal inference; ATO: account takeover; AUC: area
under the receiver operating characteristic curve; BAS: bounded adaptive
step-up; IP: Internet Protocol; MLP: multilayer perceptron; NIST:
National Institute of Standards and Technology; RBA: risk-based
authentication; ROC: receiver operating characteristic.

\hypertarget{declarations}{%
\section{Declarations}\label{declarations}}

\textbf{CRediT authorship contribution statement.} Zablon Ombiro:
Conceptualization, Supervision, Writing -- review and editing.

\textbf{Declaration of competing interest.} The author declares that he
has no known competing financial interests or personal relationships
that could have appeared to influence the work reported in this paper.

\textbf{Declaration of generative AI use.} During the preparation of
this work, the author used LLMs to assist with code development and to
improve the readability and language of the manuscript. Generative AI
was not used to conceive the research idea, formulate the theory, or
draw conclusions. All intellectual contributions and the final text
remain the responsibility of the author.

\textbf{Funding.} No specific funding was received for this work.

\textbf{Data availability.} The data sets analysed are public: the Login
Data Set for RBA (Wiefling et al.~2022; CC BY 4.0) and the credit-card
fraud data (Dal Pozzolo et al.~2015). The source code and the result
files that regenerate every table and figure are available at
https://github.com/IncognitoGK9/risk-based-authentication-friction-control.

\hypertarget{references}{%
\section{References}\label{references}}

Alencar B, Cassales G, Gomes HM, Prazeres C, Rios T, Bifet A, Rios R
(2026) Concept drift detection in delayed and partially labeled data
streams: an experimental survey. Digit Signal Process 182:106325.
https://doi.org/10.1016/j.dsp.2026.106325

Angelopoulos AN, Barber RF, Bates S (2024a) Online conformal prediction
with decaying step sizes. In: Proceedings of the 41st International
Conference on Machine Learning, PMLR 235:1616--1630

Angelopoulos AN, Bates S, Fisch A, Lei L, Schuster T (2024b) Conformal
risk control. In: International Conference on Learning Representations
(ICLR). arXiv:2208.02814

Angelopoulos AN, Candès EJ, Tibshirani RJ (2023) Conformal PID control
for time series prediction. Adv Neural Inf Process Syst 36

Atarmla A-R (2026) The price of self-calibration: exact evidence budgets
and manufactured blind sets in adaptive monitoring. arXiv:2609.23254

Barber RF, Candès EJ, Ramdas A, Tibshirani RJ (2023) Conformal
prediction beyond exchangeability. Ann Stat 51(2):816--845.
https://doi.org/10.1214/23-AOS2276

Bashari M, Sesia M, Romano Y (2025) Robust conformal outlier detection
under contaminated reference data. In: Proceedings of the 42nd
International Conference on Machine Learning, PMLR 267:3091--3141

Bastani O, Gupta V, Jung C, Noarov G, Ramalingam R, Roth A (2022)
Practical adversarial multivalid conformal prediction. Adv Neural Inf
Process Syst 35

Bates S, Candès E, Lei L, Romano Y, Sesia M (2023) Testing for outliers
with conformal p-values. Ann Stat 51(1):149--178.
https://doi.org/10.1214/22-AOS2244

Bharti B, Pal A, Teneggi J, Sulam J (2026) Parameter-free and group
conditional online conformal prediction. arXiv:2606.00419

Bhatnagar A, Wang H, Xiong C, Bai Y (2023) Improved online conformal
prediction via strongly adaptive online learning. In: Proceedings of the
40th International Conference on Machine Learning, PMLR 202:2337--2363

Bista B, Jadhav DH, Choudhary V, Saxena G, Perumal AP, Subedi A,
Ammineni J (2026) ConformalGuard: false-positive-controlled action
gating for LM classifiers. arXiv:2610.14365

Bridges RA, Jamieson JD, Reed JW (2017) Setting the threshold for high
throughput detectors: a mathematical approach for ensembles of dynamic,
heterogeneous, probabilistic anomaly detectors. arXiv:1710.09422

Dal Pozzolo A, Boracchi G, Caelen O, Alippi C, Bontempi G (2018) Credit
card fraud detection: a realistic modeling and a novel learning
strategy. IEEE Trans Neural Netw Learn Syst 29(8):3784--3797.
https://doi.org/10.1109/TNNLS.2017.2736643

Dal Pozzolo A, Caelen O, Johnson RA, Bontempi G (2015) Calibrating
probability with undersampling for unbalanced classification. In: 2015
IEEE Symposium Series on Computational Intelligence, pp 159--166.
https://doi.org/10.1109/SSCI.2015.33

De Toni G, Consonni C, Purificato E, Gomez E, Lepri B (2026) With a
little help from my friends: collective manipulation in risk-controlling
recommender systems. arXiv:2603.28476

El Halabi L, Brandt A (2026) Adaptive conformal inference under delayed
feedback: coverage guarantees and a delay-to-memory diagnostic.
arXiv:2609.07251

Freeman D, Jain S, Dürmuth M, Biggio B, Giacinto G (2016) Who are you? A
statistical approach to measuring user authenticity. In: Network and
Distributed System Security Symposium (NDSS).
https://doi.org/10.14722/ndss.2016.23240

Ge H, Bastani H, Bastani O (2025) Stochastic online conformal prediction
with semi-bandit feedback. In: Proceedings of the 42nd International
Conference on Machine Learning, PMLR 267:18954--18965

Gibbs I, Candès EJ (2021) Adaptive conformal inference under
distribution shift. Adv Neural Inf Process Syst 34. arXiv:2106.00170

Gibbs I, Candès EJ (2024) Conformal inference for online prediction with
arbitrary distribution shifts. J Mach Learn Res 25(162):1--36

Hennhöfer O, Kirsch M, Preisach C (2026) Conformal anomaly detection in
Python: moving beyond heuristic thresholds with nonconform.
arXiv:2605.13642

Ke G, Meng Q, Finley T, Wang T, Chen W, Ma W, Ye Q, Liu T-Y (2017)
LightGBM: a highly efficient gradient boosting decision tree. Adv Neural
Inf Process Syst 30

Khadka S, Das S (2026) Towards a risk-cost model for financial adaptive
authentication. arXiv:2605.02979

Kloft M, Laskov P (2012) Security analysis of online centroid anomaly
detection. J Mach Learn Res 13:3681--3724

Liu FT, Ting KM, Zhou Z-H (2008) Isolation forest. In: 2008 IEEE
International Conference on Data Mining, pp 413--422.
https://doi.org/10.1109/ICDM.2008.17

Martinez Gil N, O'Donncha F, Gifford WM, Zhou N, Patel DC, Vaculin R
(2026) Adaptive conformal anomaly detection with time series foundation
models for signal monitoring. arXiv:2604.20122

Mei M, Li Y, Qian Y, Jia Z (2025) Calibrated prediction set in fault
detection with risk guarantees via significance tests. arXiv:2508.01208

NIST (2025) Digital identity guidelines: authentication and
authenticator management. NIST Special Publication 800-63B-4.
https://doi.org/10.6028/NIST.SP.800-63b-4

Ombiro Z (2016) Mobile-based multi-factor authentication scheme for
mobile banking. MSc thesis, University of Nairobi.
https://doi.org/10.5281/zenodo.24049193

Paladini T, Monti F, Polino M, Carminati M, Zanero S (2023) Fraud
detection under siege: practical poisoning attacks and defense
strategies. ACM Trans Priv Secur 26(4):1--35.
https://doi.org/10.1145/3613244

Podapati VH, Nigam D, Das S (2025) SoK: a systematic review of context-
and behavior-aware adaptive authentication in mobile environments.
arXiv:2507.21101

Rubinstein BIP, Nelson B, Huang L, Joseph AD, Lau S, Rao S, Taft N,
Tygar JD (2009) ANTIDOTE: understanding and defending against poisoning
of anomaly detectors. In: Proceedings of the 9th ACM SIGCOMM Internet
Measurement Conference, pp 1--14.
https://doi.org/10.1145/1644893.1644895

Vaswani A, Shazeer N, Parmar N, Uszkoreit J, Jones L, Gomez AN, Kaiser
Ł, Polosukhin I (2017) Attention is all you need. Adv Neural Inf Process
Syst 30

Vovk V, Gammerman A, Shafer G (2005) Algorithmic learning in a random
world. Springer, New York

Vovk V, Lindsay D, Nouretdinov I, Gammerman A (2003) Mondrian confidence
machine. Technical report, Royal Holloway, University of London

Wang B, Zecchin M, Simeone O (2026) Online conformal prediction with
corrupted feedback. arXiv:2605.20515

Wiefling S, Jørgensen PR, Thunem S, Lo Iacono L (2022) Login Data Set
for Risk-Based Authentication, version 1.0.0. Zenodo.
https://doi.org/10.5281/zenodo.6782156

Wiefling S, Jørgensen PR, Thunem S, Lo Iacono L (2023) Pump up password
security! Evaluating and enhancing risk-based authentication on a
real-world large-scale online service. ACM Trans Priv Secur 26(1):6.
https://doi.org/10.1145/3546069

Wiefling S, Lo Iacono L, Dürmuth M (2019) Is this really you? An
empirical study on risk-based authentication applied in the wild. In:
ICT Systems Security and Privacy Protection (IFIP SEC 2019), IFIP AICT
562:134--148. https://doi.org/10.1007/978-3-030-22312-0\_10

Yang H, Hong L (2025) A new approach to detecting insurance fraud.
Variance 18. https://doi.org/10.66573/001c.142767

Zaffran M, Féron O, Goude Y, Josse J, Dieuleveut A (2022) Adaptive
conformal predictions for time series. In: Proceedings of the 39th
International Conference on Machine Learning, PMLR 162:25834--25866

\end{document}